\documentclass[aps,prl,reprint]{revtex4-2}
\usepackage{amsmath,amssymb,bm,booktabs,xcolor,tikz}
\usepackage[colorlinks=true,linkcolor=blue!45!black,citecolor=blue!45!black,urlcolor=blue!45!black]{hyperref}
\newcommand{\tmix}{t_{\mathrm{mix}}}
\newcommand{\norm}[1]{\lVert#1\rVert}
\newcommand{\tr}{\operatorname{Tr}}

\definecolor{revisionblue}{rgb}{0.04,0.22,0.65}
\definecolor{memored}{rgb}{0.67,0.08,0.12}

\usepackage{etoolbox}

\definecolor{bathblue}{RGB}{32,95,139}
\definecolor{resultred}{RGB}{181,70,45}
\newtheorem{theorem}{Theorem}

\begin{document}
\title{Noise Placement and Global Mixing in Open Quantum Systems}

\author{Mingi Choe}
\author{Moon-Jin Kang}
\email{moonjinkang@kaist.ac.kr}
\affiliation{ Department of Mathematical Sciences, Korea Advanced Institute of Science and Technology, Daejeon 34141, Republic of Korea}

\date{\today}
\begin{abstract}
    We study convergence to the stationary state for interacting qubits governed by Lindblad dynamics. 
    {The hypocoercive framework of Fang, Lu, and Tong \cite{Fa25} assumes no Hamiltonian motion within the undamped sector. We allow such motion.} 
    A time-averaged coupling operator captures how this evolution changes the coupling of initially undamped operator {components} to the directly damped sector. 
    {Under observability and damping conditions in the inner product associated with a faithful stationary state, we use a resolvent-modified energy to bound the worst-case trace distance to that state.}
    For {a family of spin chains} with repeating noise patterns, uniform local observation estimates yield a mixing--time upper bound that grows polynomially with chain length at fixed local noise and interaction strengths.
{For a single boundary reservoir, we also derive an explicit mixing-time upper bound from finite-time observability.}
    These examples suggest that the noise placement may influence the global mixing time.
\end{abstract}
\maketitle

\paragraph*{Introduction} 
Noise generally degrades the fidelity of quantum computations since processes such as dephasing and energy relaxation disrupt the intended quantum evolution. 
{However, by engineering the coupling between a system and its environment, one can use dissipation to drive the system toward a target state~\cite{Ve09}.}
This possibility has motivated research into dissipation as a resource for state preparation and quantum computation\cite{Ch23,Ch23q,Ra23,Di25,Di24,Wo23,Di24s,Po25q}. 
{ The influence of environmental coupling on quantum dynamics has been widely studied across a range of physical settings ~\cite{li26s,be26r,li26g}. }
The Lindblad equation is a standard model for the Markovian dynamics of open quantum systems weakly coupled to their environments\cite{Lb76,Go76}.
In this work, we analyze the dynamics generated by the Lindblad equation.

We now introduce the Lindblad equation under study. 
We consider $N$ interacting qubits, with Hilbert-space dimension $d=2^N$, subject to time-independent Markovian noise on a selected set of sites $S$. 
With $\hbar=1$, their state evolves under the Lindblad generator
\begin{align}
\dot\rho&=\mathcal L_*(\rho)=-i[H_N,\rho]+\mathcal D_S(\rho),\label{master}\\
\mathcal D_S(\rho)&=\sum_{j\in S}\gamma_j\sum_{a=1}^{r_j}
\left(D_{ja}\rho D_{ja}-\tfrac12\{D_{ja}^2,\rho\}\right).
\label{noise}
\end{align}
Here $H_N=J\widehat H_N$ is Hermitian, $J>0$ sets the interaction scale, and $\widehat H_N$ is a dimensionless sum of bounded finite-range interaction terms. 
The jump operators $D_{ja}=D_{ja}^\dagger$ are dimensionless and supported on site $j$, $r_j$ counts its noise channels, and $\gamma_j>0$ has units of inverse time. 
Thus the jump operators are $\sqrt{\gamma_j}D_{ja}$, and $\{A,B\}=AB+BA$. 
The Hamiltonian and jump operators are held fixed in time; varying $S$ changes where dissipation acts while retaining the interaction network. 
{The Hermitian local jumps in this spin model preserve the maximally mixed state.} 
In the observable picture, the trace dual is
\begin{equation}
\mathcal L(F)=\underbrace{i[H_N,F]}_{\mathcal H(F)}
-\frac12\sum_{j\in S}\gamma_j\sum_a[D_{ja},[D_{ja},F]].
\label{dual}
\end{equation}
The second term is also denoted $\mathcal D_S$: it is self-adjoint and nonpositive in the normalized Hilbert--Schmidt inner product $\langle A,B\rangle=d^{-1}\tr(A^\dagger B)$, while $\mathcal H$ is skew-adjoint. This is the Gelfand--Naimark--Segal (GNS) inner product $\langle A,B\rangle_\sigma=\tr(\sigma A^\dagger B)$ evaluated at $\sigma=I/d$, the maximally mixed stationary state provided by unitality.

{For a stationary density matrix $\sigma$ and $0<\eta<1/2$, define the mixing time by}
\begin{equation}
{\tmix^\sigma(\eta)=\inf\left\{t\ge0:\sup_{\rho_0}\frac12
\norm{e^{t\mathcal L_*}\rho_0-\sigma}_1\le\eta\right\}},
\label{mixdef}
\end{equation}
where the supremum runs over density matrices and $\norm A_1=\tr\sqrt{A^\dagger A}$. {For the spin chains we write $\tmix=\tmix^{I/d}$.} We use dimensionless time $s=Jt$ and rate ratios $g_j=\gamma_j/J$; when all noisy sites have the same rate, these become $\gamma$ and $g=\gamma/J$. Dimensionless time bounds are divided by $J$ to recover physical times.

For Lindblad dynamics that converge to a unique stationary state, the mixing time quantifies how long the system must evolve to come within a prescribed trace distance of that state, uniformly over all initial states.
In dissipative state preparation, where the target is engineered to be the stationary state, the mixing time gives the worst--case preparation time. Estimating the mixing time therefore helps us understand how the time needed to prepare the target state changes as the number of qubits increases or the error tolerance decreases. 

Existing approaches to quantum mixing emphasize complementary information about the generator. 
Quantum $\chi^2$--divergence provides trace-norm convergence bounds to a full--rank stationary state\cite{temme}. 
For reversible dynamics, including the Davies generators and commuting Gibbs samplers studied in \cite{tem13,Ka16}, spectral--gap estimates yield trace--norm convergence bounds with a prefactor that depends on the smallest eigenvalue of the stationary state.
For certain Liouvillians, block--triangular decompositions yield lower bounds on the spectral gap and hence on the asymptotic decay rate \cite{Ba22s}.
Quantum logarithmic Sobolev and entropy-production inequalities provide another route, with improved dimension dependence when suitable functional inequalities are available~\cite{kt,Ca20,Ba23,Ba21,Gao22,Gao22r,li23,Ba22}. 
Fang, Lu, and Tong used a modified energy functional to obtain mixing--time bounds from the interplay between Hamiltonian evolution and dissipation, without an a priori estimate of the spectral gap of the full Lindbladian~\cite{Fa25}.
Li and Lu derived explicit $L^2$ decay estimates for hypocoercive Lindblad dynamics using a quantum space--time Poincare inequality\cite{li24q}.
For spatially selective noise, the dissipator alone has a large kernel, so the central issue is how coherent evolution couples that kernel to decaying directions. 

{
Our approach is motivated by compensating energy estimates in the stability analysis for the Boltzmann equation \cite{Guo04,Vi09,Dol15,CKK} and the viscous systems of conservation law \cite{Ka88n, KV-JEMS21,HKL26}.
In these problems, suitable energy corrections recover dissipation in variables that are not directly damped. 
We adapt this principle to Lindblad dynamics while retaining Hamiltonian motion within the undamped sector.    
}

\paragraph*{Hypocoercivity}
The trace-distance criterion in Eq.~\eqref{mixdef} asks whether the entire state has lost distinguishable information about its preparation. 
It bounds the difference in outcome probabilities for every measurement and every initial state. 
Decay of a single polarization or another local expectation value tests only a small part of this requirement; information may persist in other observables or in many-body correlations. 
{Our bounds control convergence to equilibrium for all observables, including those that measure many-body correlations.}

We follow the hypocoercive strategy of coupling directly damped components to components in $\ker\mathcal D_S$. 
Let $P$ be the orthogonal projection onto that kernel. The framework of Fang, Lu, and Tong uses, among its assumptions, $P\mathcal H P=0$~\cite{Fa25}, which removes coherent evolution within the undamped sector. 
We allow $P\mathcal H P\ne0$ and retain this internal evolution when assessing how undamped directions reach the dissipative sector. 
A time-averaged coupling operator and a compatible resolvent--modified energy functional provide the quantitative description. 
{The decay estimates below require observability of the undamped sector and quantitative control of the damping and coupling strengths~\cite{records}.}

{To write the evolution in dimensionless time $s=Jt$, set $\widehat{\mathcal H}=\mathcal H/J$. On traceless observables, let $u$ and $z$ denote the undamped and directly damped components, respectively. They satisfy}
\begin{equation}
u'=-Bu+C^* z,\qquad
z'=-Cu-(E+D)z. \label{blockevolution}
\end{equation}
Here, the blocks $B,E$ describe internal coherent motion, $C$ couples the sectors, and $D$ describes dissipation. 
{We allow the dimensionless block $B=-P\widehat{\mathcal H}P$ to be nonzero.}
{The isolated evolution $u'=-Bu$ preserves $\|u\|^2$ because $B$ is skew-adjoint.}
To establish decay, we use two assumptions that capture the hypocoercive mechanism. The first requires damping in the microscopic directions to which the Hamiltonian dynamics transfers macroscopic energy.

\textbf{Assumption (H1).} There is \(\lambda_{\mathrm{mic}}>0\) such that
\begin{align}\label{eq:miccoe}
	{\langle Dz,z\rangle \ge \lambda_{\mathrm{mic}}\|z\|^2,\quad z\in\operatorname{ran}(I-P).}
\end{align}

{When $P\mathcal H P=0$, the internal block $B$ vanishes and the Hamiltonian sends each macroscopic mode $u$ into the microscopic subspace. A bound $\|Cu\|^2\ge\nu\|u\|^2$ with $\nu>0$ then gives one-step observation, and (H1) supplies the damping.}
{A natural extension is to allow greater observation depth~\cite{Yu21, Cu20, Ra19, Sim26, Po20, Be11, Ac25}. Some modes in the macroscopic subspace do not couple directly to dissipation. Hamiltonian motion within this subspace can mix them with modes that do.}
Here, the observation depth is the smallest integer $m_*$ for which all nonconstant undamped operators are detected by the sequence $C,CB,\ldots,CB^{m_*-1}$:
\begin{equation}
m_* = \min\left\{m\ge1:\bigcap_{r=0}^{m-1}\ker(CB^r)=\{0\}\right\}.
\label{index}
\end{equation}
This is a structural measure of coupling depth, not a relaxation time. 
{ For finite $m_*$, every nonzero $u$ in the traceless undamped sector is detected by some $CB^r$ with $0\leq r <m_*$. In particular, $m_*=1$ when $C$ itself detects every such $u$ in a nonzero sector.}
If such a direction survives at every order, we set $m_*=\infty$. We set $m_*=0$ when no nonconstant undamped sector exists. Thus, we need the following assumption.

\textbf{Assumption (H2).} 
\begin{align}\label{eq:obsdep}
	m_*<\infty.
\end{align}

\paragraph*{Noise Geometry}
Local coupling to an environment can relax an extended interacting system even when most sites are not directly exposed to noise.
Coherent interactions spread operator components initially confined to regions without direct noise into channels on which the dissipator acts. 
This raises a physical design question: which spatial arrangements of local noise guarantee convergence from every initial state, and how does the required time grow as more degrees of freedom are added? 
A useful answer should connect the accessibility of dissipation to a quantitative bound on information loss throughout the system.

{
When dissipation acts only on selected sites, interactions among the remaining spins can make $P\widehat{\mathcal H}P$ nonzero. 
Allowing this internal motion lets us retain all exchange bonds. 
For repeated noise patterns, uniform local observation estimates and a resolvent-modified energy yield a polynomial upper bound on the global mixing time. 
For a single boundary reservoir, a finite-time observation estimate gives an explicit upper bound without requiring a lower bound on many-body frequency spacings.
}

\paragraph*{Theoretical framework}
{For the Lindblad dynamic~\eqref{dual}, removing the centered direction gives the space}  $\mathcal H_{0}=\{F:\tr (\sigma F)=0\}$ with the GNS inner product. 
Let $P$ project orthogonally onto $\mathcal K_0=\ker\mathcal D_S\cap\mathcal H_0$, and set $Q=I_{\mathcal H_0}-P$, $\widetilde{\mathcal H}_0=Q\mathcal H_0$. {For any traceless observable $F$, this gives the decomposition}
\begin{equation}
\mathcal H_0=\mathcal K_0\oplus\widetilde{\mathcal H}_0,\qquad
{F=u+z,\quad u=PF,\quad z=QF.}
\label{sectors}
\end{equation}
For Hermitian jumps, {$\mathcal K_0$} consists of traceless operators commuting with every selected $D_{ja}$. 
These components are instantaneously undamped, while $\widetilde{\mathcal H}_0$ is directly damped; no time-scale separation is assumed.

In dimensionless time $s=Jt$, write $\widehat{\mathcal H}=\mathcal H/J$ and $\widehat{\mathcal D}=\mathcal D_S/J$. The projected blocks, restricted to their respective domains, are
\begin{align}
B&=-P\widehat{\mathcal H}P,& C&=-Q\widehat{\mathcal H}P,\nonumber\\
E&=-Q\widehat{\mathcal H}Q,& D&=-Q\widehat{\mathcal D}Q.
\label{blockdefs}
\end{align}
Self-adjointness of the dissipator gives its block-diagonal form, while the coherent part retains the coupling between the sectors:
\begin{equation}
\widehat{\mathcal D}=\begin{pmatrix}0&0\\0&-D\end{pmatrix},
\qquad
\mathsf L:=\frac{\mathcal L}{J}
=\begin{pmatrix}-B&C^\dagger\\-C&-E-D\end{pmatrix}.
\label{blockgenerator}
\end{equation}
Here $B^{*}=-B$, $E^{*}=-E$, and $D=D^{*}\succeq\lambda_{\mathrm{mic}} I_{\widetilde{\mathcal H}_0}$ with $\lambda_{\mathrm{mic}}>0$ for each finite system with $\widetilde{\mathcal H}_0\ne\{0\}$. The full generator retains the off-diagonal transfer responsible for {hypocoercivity}.
The resulting system is \eqref{blockevolution}.
Note that the component with $Cu\ne0$ is directly exposed; one with $Cu=0$ but $CBu\ne0$ needs internal motion first. 
This decomposition retains the physical interaction network.

The \emph{strength} of the coupling is a separate quantity. A useful diagnostic is the time-averaged observation operator
\begin{equation}
W_\tau=\frac1\tau\int_0^\tau
 e^{-sB}C^* C e^{sB}\,ds,
\qquad \overline M=\lim_{\tau\to\infty}W_\tau.
\label{gramian}
\end{equation}
{ For a unit vector $u\in\mathcal K_0$, $\langle u,W_\tau u\rangle$ is the average of $\|Ce^{sB}u\|^2$ {over the observation window $0<s<\tau$}. Its smallest possible value is $\lambda_{\mathrm{min}}(W_\tau)$.} 
Finite observation depth guarantees $W_\tau\succ0$ for any $\tau>0$ and $\overline M\succ0$ in a fixed finite system. 
Quantitative mixing requires bounds $W_\tau\succeq a_\tau {I_{\mathcal K_0}}$, $D\succeq\lambda_{\mathrm{mic}} I_{\widetilde{\mathcal H}_0}$, and control of the coherent blocks. 
We therefore address observable coupled block systems with controlled damping and coupling strengths.

We obtain such bounds from a quadratic functional that incorporates correlations between damped and undamped components. 
Its defining ingredients are the resolvent $(\alpha I+\overline M)^{-1}$ and a compensating term for coherent motion within the undamped sector. 
The resolvent reweights directions with different averaged couplings. 
Modifying both terms consistently allows $B\ne0$ and arbitrary finite observation depth. 
{ For the noisy-pair geometry below, the averaged coupling operator is a sum of local terms. A lower bound on one undamped region then gives a lower bound on the traceless undamped sector of the whole chain.}
{The resulting energy estimate also gives a mixing bound for a general faithful stationary state when the metric is constructed in the corresponding GNS inner product.}

\begin{theorem}\label{thm:mainn}
{
Let $T_t=e^{t\mathcal L}$ be a quantum Markov semigroup on $M_d(\mathbb C)$, $d\ge2$, acting on observables. Suppose its trace dual $T_{t,*}$ fixes a density matrix $\sigma>0$. Assume there exist a positive definite metric $\mathsf H$ on this space and a rate $\lambda>0$ such that
\[
 -\tfrac12(\mathsf L^{*}\mathsf H+\mathsf H\mathsf L)
 \succeq \lambda\mathsf H,\qquad
 \kappa=\frac{\lambda_{\max}(\mathsf H)}{\lambda_{\min}(\mathsf H)} .
\]
Conditions (H1) and (H2) on $\mathcal H_{\sigma,0}$ suffice for this metric estimate, with projections and adjoints taken in the GNS inner product.
Then for every initial density matrix $\rho_0$, the state $\rho_t=T_{t,*}\rho_0$ satisfies
\begin{equation}
 \tfrac12\norm{\rho_t-\sigma}_1
 \le \tfrac{\sqrt\kappa}{2} e^{-J\lambda t}
       \sqrt{\tr(\rho_0^2\sigma^{-1})-1}.
 \label{eq:stateinitial}
\end{equation}
In particular, $\sigma$ is the unique stationary state. With $\sigma_{\min}=\lambda_{\min}(\sigma)$ and $0<\eta<1/2$,
\begin{equation}\label{eq:nontracialmix}
 \tmix^\sigma(\eta)\le\frac{1}{J\lambda}
 \log\frac{\sqrt{\kappa(\sigma_{\min}^{-1}-1)}}{2\eta}.
\end{equation}
}
\end{theorem}

{The trace-distance step follows by duality in the GNS inner product. Theorem~4.2 of the Supplemental Material~\cite{records} gives the full proof.}

{Let $G_\alpha=\overline M(\alpha I+\overline M)^{-1}$, $\alpha\ge0$. Theorem~4.1 of the Supplemental Material~\cite{records} gives an explicit choice of $\varepsilon>0$ for which one may take
\[
 \lambda=\tfrac13\min\{\varepsilon\lambda_{\min}(G_\alpha),\lambda_{\mathrm{mic}}\},
 \qquad \kappa\le3 .
\]
}
{
For the Hermitian-jump model~\eqref{dual}, $\sigma=I/d$ is stationary. 
Under (H1) and (H2), Theorem~\ref{thm:mainn} gives convergence to $I/d$ from every initial state.
Here $\sigma_{\min}^{-1}=d=2^N$, yielding the factor $\sqrt{\kappa(2^N-1)}$ in the spin-chain mixing bound.}

\paragraph*{Physical examples}
To compare noise placements, we fix the local jump family and its normalization and take $\gamma_j=\gamma$ on each selected site.
Moving a fixed number of identical reservoirs then changes their geometry at fixed local strengths. 
Increasing $k=|S|$ also increases the total dissipative resource: the sum of channel rates is $\gamma\sum_{j\in S}r_j$, equal to $kr\gamma$ for $r$ identical channels per site.  
{We compare both fixed local rates and a fixed total rate.}

The framework also applies to other local spin Hamiltonians and Hermitian noise satisfying (H1) and (H2). We choose the isotropic Heisenberg chain because it retains coherent motion inside undamped regions and admits explicit local Pauli calculations.

We now specialize to an open isotropic Heisenberg chain {of $N\ge2$ spins} with uniform exchange and three-axis depolarization on selected sites:
\begin{align}
H_N&=J\sum_{j=1}^{N-1}(X_jX_{j+1}+Y_jY_{j+1}+Z_jZ_{j+1}),\label{ham}\\
\mathcal D_S(\rho)&=\gamma\sum_{j\in S}\sum_{a=x,y,z}
(\sigma_a^{(j)}\rho\sigma_a^{(j)}-\rho).\label{paulinoise}
\end{align}
{Here $X_j,Y_j,Z_j$ are the Pauli matrices on site $j$, extended by the identity elsewhere. They give the three local jumps $D_{ja}=\sigma_a^{(j)}$ in Eq.~\eqref{noise}.} A single-site Pauli polarization decays at rate $4\gamma$ under its local dissipator. 

\begin{figure}[!htbp]
\centering
\includegraphics[width=0.8\linewidth]{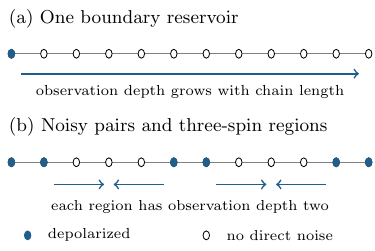}
\caption{{All exchange bonds are present. (a) Noise at one end gives observation depth $N-1$. (b) Noisy pairs at both ends and between three-spin undamped regions give depth two. Arrows mark the exchange steps that couple undamped observables to a noisy site.}}
\label{geometry}
\end{figure}

We now consider the geometry in Fig.~\ref{geometry}(b): a sequence of three spins without direct noise, separated by noisy pairs, with a noisy pair at each end. With $q$ undamped regions,
\begin{equation}
N=5q+2,\qquad k=2q+2,\qquad q\ge1.
\label{counts}
\end{equation}
The noisy-site density approaches $2/5$ as the chain grows. The remaining sites form genuine interacting regions. Their internal Heisenberg exchange produces $B\ne0$ even after projection onto the undamped sector.

{ Each noisy spin at an interface borders a single undamped region. Different regions therefore couple to distinct noisy sites, giving orthogonal contributions to the squared coupling. All exchange bonds remain active.} 
The projected coherent motion and its averaged observation operator decompose into sums over regions.

Within one three-spin region, the two end spins are directly exposed to the neighboring noisy sites. Operator components confined to the central spin require one additional internal exchange step. Accordingly, the region has observation depth two. Adding more copies increases the number of operator degrees of freedom while leaving this depth unchanged.

The quantitative local result is
\begin{equation}
m_*=2,\qquad W_{\mathrm{loc},\pi}
=\overline M_{\mathrm{loc}}\succeq4I.
\label{local}
\end{equation}
This local bound guarantees that no nonconstant direction remains hidden throughout an internal coherent cycle~\cite{records}. 
The local compensating term also has a bounded norm. These local estimates extend to any number of repeated regions, giving a uniform lower bound for the averaged observation of every global nonconstant undamped direction.

For this geometry, the resulting mixing bound is
\begin{equation}
\tmix(\eta)\le\frac{C_g}{J}N^2
\left[N+\log\frac1\eta\right],
\label{polynomial}
\end{equation}
where $C_g$ is independent of $N$ at fixed $g>0$. In particular, the guaranteed time grows at most cubically with $N$ for fixed error. A fully explicit version is
\begin{align}
b_N&=6\sqrt q+8(N-1)+4g,\nonumber\\
\varepsilon_N&=\min\left\{\frac15,\frac{4g}{8+b_N^2}\right\},\nonumber\\
\tmix(\eta)&\le\frac3{J\varepsilon_N}
\log\frac{\sqrt{3(2^N-1)}}{2\eta}.
\label{explicit}
\end{align}

{The explicit dependence on $g$ in Eq.~\eqref{explicit} also gives a bound at fixed total channel rate $\Gamma_{\mathrm{tot}}=3k\gamma$. Set $a=\Gamma_{\mathrm{tot}}/J>0$. Since $k=2q+2$ grows linearly with $N$, substituting $g=a/(3k)$ gives $b_N=O_a(N)$ and $\varepsilon_N^{-1}=O_a(N^3)$. Hence
\begin{equation*}
\tmix(\eta)\le \frac{C_a}{J}N^3\left[N+\log\frac1\eta\right],
\end{equation*}
where $C_a$ is independent of $N$ and $\eta$. At fixed accuracy this is an $O_a(N^4/J)$ upper bound.}

The physical implication is that coherent dynamics inside regions without direct noise can coexist with a uniform local route to dissipation. 
In this construction, the observation depth does not grow as the total chain is extended. 
Size dependence remains in controlling the coupled dynamics and in converting a norm estimate to a global trace-distance guarantee. 

The same construction can use regions of any fixed length $\ell$ between noisy pairs. Their observation depth is $\lceil\ell/2\rceil$, and the noisy-site density approaches $2/(\ell+2)$. For each fixed $\ell$, the bound retains the form of Eq.~\eqref{polynomial}, with a constant $C_{\ell,g}${, as proved in the fixed-length corollary of the Supplemental Material~\cite{records}}. Thus lower reservoir density can be traded against longer internal transfer paths. If $\ell$ grows with $N$, the local constants must also be controlled; a polynomial guarantee does not follow merely from repeating the construction.

\paragraph*{Boundary noise and coherent relaxation}
A single boundary reservoir provides a complementary limit. For $S=\{1\}$, the observation depth is $N-1$: information at the far end must be connected through an increasing number of exchange steps. An analytic upper bound is
\begin{align}
\tmix(\eta)&\le\frac1J\exp[O_g(N\log N)]
\left[N+\log\frac1\eta\right]
\label{boundaryupper}
\end{align}
for $N\ge3$.

\paragraph*{Geometry, symmetry, and physical interpretation}

The observation depth separates several features that would otherwise be conflated. It need not increase with system size: repeating a fixed undamped region keeps it constant. It also does not specify the strength of the coupling. Even an immediately exposed component can relax slowly if the relevant exchange matrix element is weak. {Our upper bounds use quantitative coupling estimates and specify how the local noise rate scales with $N$.}

Direct exposure does not require frozen internal dynamics. For example, repeating the pattern
\begin{equation}
\circ\bullet\circ\bullet\circ\;\circ\bullet\circ\bullet\circ
\label{indexone}
\end{equation}
with $\bullet$ denoting a noisy site gives an index-one example with $B\ne0$. 
{ With at least two copies of the five-site pattern, exchange across each join gives $B\neq0$. The overlapping coupling constraints at the noisy sites make $C$ injective on $\mathcal K_0$, so $m_*=1$.} 
This example distinguishes the absence of hidden directions from the absence of coherent motion.

{
Noise placement determines how information reaches dissipative channels and which symmetries survive. 
Any nonscalar observable commuting with $H_N$ and all selected $D_{ja}$ is conserved under Eq.~\eqref{dual}. 
For example, in a uniform odd-length chain with a single centeral resorvoir, spatial reflection commutes with $H_N$ and all three Pauli noise operators at the center.
This conserved symmetry prevents global mixing to $I/d$, showing that proximity to a reservoir alone cannot guarantee relaxation.
}

{ With noise only at the center of a uniform odd--length chain, reflection is a conserved observable. Global mixing requires a placement that exposes every traceless undamped observable to dissipation. Size--dependent bounds also require quantitative control of that coupling.} 
To quantify mixing as the system grows, we also require a lower bound on the time--averaged coupling of initially undamped components to dissipation. 
Pairs of reservoirs separated by interacting regions of fixed length provide one sufficient construction.

\paragraph*{Conclusion}
Local depolarization can erase information throughout an interacting spin chain through coherent transfer into dissipative channels. 
The geometry of these channels controls which operator directions remain hidden and how much internal evolution is needed to expose them. 
A repeated arrangement of noisy pairs keeps both the observation depth and the local averaged coupling under control, while preserving active coherent dynamics. 
It consequently admits a polynomial bound for global mixing.

{
At fixed accuracy, the repeated three-spin geometry gives upper bounds of order $N^3/J$ at fixed local rate ratio $g$ and $N^4/J$ at fixed total rate ratio $\Gamma_{\mathrm{tot}}/J$. 
For a single boundary reservoir, finite-time observability gives an explicit upper bound. 
The optimal scaling with system size and the optimal placement at fixed total rate remain open. 
Other questions concern undamped regions whose length grows with $N$ and the relation between global mixing and the decay of a local spin polarization.}
Resolving these questions would turn the present sufficient noise architectures into a quantitative theory of reservoir placement.

\section*{Acknowledgments}
\begin{acknowledgments}
The authors are partially supported by the National Research Foundation of Korea (NRFRS-2024-00361663).
\end{acknowledgments}

\section*{AI Use Disclosure}
We used ChatGPT (OpenAI, [GPT-6.2 ASTRA]) to help derive the mixing-time bounds for the Heisenberg spin chain presented in Sec. 5 of the Supplemental Material. 
In particular, we used a proof generated by ChatGPT to establish lower bounds on the observation operator for specific arrangements of noisy sites. 
We also used ChatGPT to edit the English and identify typographical errors in the manuscript. 
We take full responsibility for the correctness of the results.

\section*{Data Availability}
No data were created or analyzed in this study.

\bibliographystyle{apsrev4-2}
\bibliography{reference}

\end{document}


\bibliographystyle{plain}

\date{November 9, 2026}

\keywords{Open quantum systems, Hypocoercivity, Kawashima compensator, Mixing time, Stability}


\begin{abstract}
We give detailed proofs of the macro--micro hypocoercivity estimates used
for open quantum systems. A finite observation depth yields positive
observation Gramians and an explicit Kawashima compensator. We derive
the associated decay rates, the resolvent-modified energy estimate, and
the Schr\"odinger-picture trace-distance estimate for a faithful stationary
state, with the tracial formula as a special case. For depolarized Heisenberg
chains we give analytic local estimates and derive global bounds for repeated quiet
regions, an explicit all-size boundary bound, and the stated examples
of direct observation and symmetry obstruction.
\end{abstract}
\maketitle


\section{Introduction}
\setcounter{equation}{0}

\subsection{Main results}

Let $\mathcal A=M_d(\mathbb C)$ be the algebra of $d\times d$ complex matrices.
We work on $\mathcal H_\sigma=(\mathcal A,\langle\cdot,\cdot\rangle_\sigma)$.
Here, the inner product is the GNS inner product, that is, $\langle F, G\rangle_\sigma = \tr(\sigma F^\dagger G)$ for a faithful density matrix $\sigma$, i.e. $\sigma>0$ and $\tr \sigma = 1$. 
$F^\dagger$ is the Hermitian adjoint of $F$.
Throughout the abstract argument, $A,D$ are linear operators on
$\mathcal H_\sigma$ satisfying
\begin{equation}\label{eq:standing}
A^{*_\sigma}=-A,\qquad D^{*_\sigma}=D\succeq0,\qquad AI=DI=0.
\end{equation}
Here $T^{*_\sigma}$ denotes the adjoint for the GNS inner product,
which is conjugate-linear in its first argument. The conditions on $I$
are part of the standing assumptions, in addition to (H1)--(H2).
For Hamiltonian commutators and Hermitian Lindblad jumps in the tracial
inner product these conditions hold automatically.
For notational simplicity, we suppress the dependence on $\sigma$ in the notation for the adjoint.
Now, we study the following equation.
\begin{align}\label{eq:maineq}
	\partial_t F + AF + DF = 0, \quad L:= -(A+D).
\end{align}

We first estimate relaxation of observables toward their $\sigma$-mean.
For Lindblad dynamics the corresponding state-mixing estimate is derived
in {Theorem~\ref{prop:mixing}}.
Therefore, our main focus is the dynamics of fluctuations. 
More precisely, the fluctuation is represented by
\begin{align} \label{eq:fluc0}
F-\frac{\langle I, F\rangle_\sigma}{\langle I, I\rangle_\sigma}I = F- \tr(\sigma F) I.
\end{align}
We therefore study the centered observable space
\begin{align} \label{eq:solsp}
\mathcal H_0 := \{F\in \mathcal A\,: \, \tr(\sigma F)=0\}.
\end{align}

The standing assumptions imply $LI=L^*I=0$ and
\[
\langle I,AF\rangle_\sigma=\langle A^*I,F\rangle_\sigma=0,
\qquad
\langle I,DF\rangle_\sigma=\langle D^*I,F\rangle_\sigma=0.
\]
Thus $A,D,L$ and their adjoints preserve $\mathcal H_0$.
No complete positivity is needed for the abstract stability theorem;
when a mixing-time conclusion is drawn we additionally assume the
specified Lindblad dynamics.

Since we use the hypocoercivity in kinetic theory, it is natural to consider the following macro-micro decomposition.
Here, the macroscopic space is $\mathcal K:= \ker D$ and the macroscopic projection is $P_0:\mathcal H_\sigma \rightarrow \mathcal K$. 
Since $D$ is self-adjoint, the microscopic projcetion is $P_1:\mathcal H_\sigma \rightarrow \mathcal K^\perp$, that is, $P_1=\mathrm{Id}-P_0$.
Since $DI=0$, we have $P_0I=I$ and $P_1I=0$. Consequently
\[
\langle I,P_0F\rangle_\sigma=\langle I,F\rangle_\sigma,
\qquad \langle I,P_1F\rangle_\sigma=0.
\]
In particular $P_0\mathcal H_0=\mathcal K_0$ and
$P_1\mathcal H_0=\mathcal K^\perp$, so all the following restricted
blocks are well defined. The symbol $D$ in a microscopic block denotes
$D|_{P_1\mathcal H_0}$.
By applying the macroscopic and microscopic projections to equation \eqref{eq:maineq}, we obtain the following equivalent system.
\begin{align}
	&\partial_t u + Bu - C^*g = 0, \label{eq:maineq1}\\
	&\partial_t g + Cu + Eg + Dg = 0 \label{eq:maineq2} 
\end{align}
where 
\begin{align*}
	F = u + g, \quad  u:=P_0F, \quad g=P_1F
\end{align*}
and
\begin{align*}
&B:= P_0AP_0:\mathcal K_0(:=\mathcal H_0\cap \mathcal K)\rightarrow \mathcal K_0, \qquad C:= P_1AP_0:\mathcal K_0 \rightarrow P_1 \mathcal H_0,\\
&E:=P_1AP_1:P_1\mathcal H_0 \rightarrow P_1\mathcal H_0. 
\end{align*}
Note that 
\begin{align*}
B^* = - B, \quad C^* = -P_0AP_1, \quad E^* = -E
\end{align*}
since $A^*=-A$.
From the perspective of kinetic theory, we refer to $u$ as the macroscopic variable and $g$ as the microscopic variable.

The Hamiltonian motion $B$ generally does not itself dissipate the energy of the macroscopic variable. 
Since our goal is to understand how the macroscopic energy decays, we exploit a hypocoercive structure that gradually transfers energy from the macroscopic component into other directions where dissipation become effective.
To implement this mechanism, we impose the following two assumptions. 
The first is a damping condition on the microscopic component.
Roughly speaking, this assumption ensures that once the macroscopic component is suitably transported by the Hamiltonian motion into an appropriate subspace, its energy can be dissipated there.

\vspace{2mm}
\noindent \textbf{Assumption (H1).} (Microscopic coercivity) 
\vspace{2mm}

There is \(\lambda_{\mathrm{mic}}>0\) such that
\begin{align}\label{eq:miccoe}
	\langle Dg, g\rangle_\sigma \ge \lambda_{\mathrm{mic}} \|g\|_{\sigma}^2, \quad g\in P_1\mathcal H_0.
\end{align}
\vspace{2mm}

To estimate the mixing time of the Lindbladian dynamics, Fang's approach(\cite{Fa25}) imposes the following two conditions. 
\begin{align}\label{eq:facon}
\|AP_0F\|_\sigma^2\ge \nu \|P_0F\|_\sigma^2, \quad P_0AP_0\equiv 0.
\end{align}
A closer look reveals that there consist of a Poincare-type inequality and an assumption that every component of the macroscopic part can be controlled by the dissipative subspace after a single action of the Hamiltonian motion. 
The latter is a crucial condition and, at the same time, a rather strong assumption.
Roughly speaking, it amounts to assuming that the Hamiltonian motion maps the macroscopic space into the dissipative directions through an injective map that is bounded below; the macroscopic and microscopic dimensions need not agree.
From this perspective, a natural generalization is suggested by the finite observation depth{(Kalman index, Hypocoercive index)} which plays a fundamental role in control theory(\cite{Yu21, Cu20, Ra19, Po20}) and hyperbolic systems(\cite{Sim26, Be11, Ac25}).

With these considerations in mind, we define the following chain.
\begin{align}
\mathcal O^{(n)} := \bigcap_{j=0}^{n-1} \ker(CB^{j}) \subset \mathcal K_0. 
\end{align}
\vspace{2mm}

\noindent \textbf{Assumption (H2).} (Finite observation depth)
\vspace{2mm}

{
If $\mathcal K_0\ne\{0\}$, assume that $\mathcal O^{(n)}=\{0\}$ for
some $n\ge1$. The observation depth $m_0$ is the least such $n$.
If $\mathcal K_0=\{0\}$, set $m_0=0$.}
\vspace{2mm}

\begin{theorem}\label{thm:main}
	Under the standing assumptions \eqref{eq:standing}, assume microscopic coercivity (H1) and the finite observation depth (H2). Then there are constants $\Gamma<\infty$ and $\widetilde\lambda>0$ such that every solution of \eqref{eq:maineq} with $F(0)\in\mathcal H_0$ satisfies
	\begin{align}\label{eq:main0}
		\|F(t)\|_\sigma \le \Gamma e^{-\widetilde\lambda t}\|F(0)\|_\sigma.
	\end{align}
\end{theorem}

\subsection{Ideas of the proof}
The basic energy dissipates only $g$. The finite-time Gramian measures
the directions revealed by the internal motion $e^{sB}$. Under (H2)
it is strictly positive, and an integration by parts constructs $S_\tau$
such that $C^*C+[S_\tau,B]=G_\tau/\tau$. Adding the cross term
$\operatorname{Re}\langle Cu,g\rangle_\sigma$ and the quadratic term
$\langle S_\tau u,u\rangle_\sigma$ then produces macroscopic dissipation.
We retain all mixed terms before choosing $\varepsilon$; this gives
the explicit constants in Theorem~\ref{thm:quhyt}.
If $\mathcal K_0=\{0\}$, (H1) already gives
$\|F(t)\|_\sigma\le e^{-\lambda_{\mathrm{mic}}t}\|F(0)\|_\sigma$.
We henceforth treat $\mathcal K_0\ne\{0\}$.

\section{Preliminaries}
\setcounter{equation}{0}
\subsection{GNS Hilbert space}

If
\(T:\Hcal_\sigma\to\Hcal_\sigma\) is a superoperator, its GNS adjoint is
defined by
\[
 \langle TX,Y\rangle_\sigma=\langle X , T^{*}Y\rangle_\sigma.
\]
Let \(T^\dagger_{\mathrm{HS}}\) denote the Hilbert--Schmidt adjoint and let the right multiplication \(R_\sigma(Y)=Y\sigma\).  
Since
\[
 \langle X, Y\rangle_\sigma=\tr(\sigma X^\dagger Y) = \tr(X^\dagger Y\sigma)
 =\langle X,R_\sigma Y\rangle_{\mathrm{HS}},
\]
one obtains
\begin{equation}\label{eq:gnsadj}
 T^{*}
 =R_\sigma^{-1}T^\dagger_{\mathrm{HS}}R_\sigma,
 \qquad
 T^{*}(Y)
 =T^\dagger_{\mathrm{HS}}(Y\sigma)\sigma^{-1}.
\end{equation}

\subsection{Finite observation depth}

If $\mathcal K_0=\{0\}$, all centered observables are microscopic.
By (H1), the derivative of $\|F(t)\|_\sigma^2$ is at most
$-2\lambda_{\mathrm{mic}}\|F(t)\|_\sigma^2$, proving
Theorem~\ref{thm:main} directly. {Theorem~\ref{prop:mixing}}
then applies with the identity metric and the same norm decay rate
in the chosen time units. The macroscopic minimum eigenvalues and
polynomial reductions below concern $\mathcal K_0\ne\{0\}$.
The Kawashima-Shizuta condition ensures that every nondissipative degree of freedom is coupled to the dissiaptive directions through the conservative dynamics(\cite{Sh85}). 
In this sense, it can be viewed as an algebraic condition on the coupling between the conservative and dissipative parts. 

In finite dimensions, this condition admits a particularly transparent interpretation: it is closedly related, and in the standard partially dissipative setting equivalent, to a finite observation depth from the control theory. 
Thus, although dissipation acts only on a proper subspace, repeated action of the conservative dynamics transfers every nontrivial mode toward directions on which dissipation is effective. 

From this viewpoint, the Kawashima-Shizuta condition can be regarded as a finite-dimensional algebraic formulation of the hypocoercive mechanism(\cite{Vi09}).
Indeed, as observed in Villani's framework, the absence of a nontrivial invariant subspace contained in the kernel of the dissipative operator is precisely the type of coupling that allows conservative and dissipative effects to combine into an effective coercivity.

\begin{proposition}\label{prop:maccoe}
If the finite observation depth (H2) with the observation depth $m_0$ holds and
\(r\ge m_0\), then
\begin{equation}\label{eq:jcoyt}
 \kappa_{r}
 :=\lambda_{\min}\!\left(
   \sum_{j=0}^{r-1}(B^j)^*C^*CB^j
 \right)>0.
\end{equation} 
Therefore, there is a positive constant $\kappa_{\mathrm{mac}}$ such that
\begin{equation}\label{eq:maccoe0}
\sum_{j=0}^{m_0-1} \|CB^ju\|_\sigma^2\ge \kappa_{\mathrm{mac}} \|u\|_\sigma^2 \qquad \text{for all }u\in\mathcal K_0.
\end{equation}
More generally, for every \(h>0\),
\begin{equation}\label{eq:weiant}
 \kappa_{r}(h)
 :=\lambda_{\min}\!\left(
   \sum_{j=0}^{r-1}h^{2j}(B^j)^*C^*CB^j
 \right)>0.
\end{equation}
and there is a positive constant $\kappa_{\mathrm{mac},h}$ such that 
\begin{equation}\label{eq:maccoeh}
\sum_{j=0}^{m_0-1} h^{2j}\|CB^ju\|_\sigma^2\ge \kappa_{\mathrm{mac}, h} \|u\|_\sigma^2 \qquad \text{for all }u\in\mathcal K_0.
\end{equation}
Here, $\lambda_{\min}(X)$ is the smallest eigenvalue of $X$.
\end{proposition}

\begin{proof}
For $h>0$ define $N_r(h)=\sum_{j=0}^{r-1}h^{2j}(B^j)^*C^*CB^j$.
Then
\begin{equation}\label{eq:matcc}
\langle u,N_r(h)u\rangle_\sigma
=\sum_{j=0}^{r-1}h^{2j}\|CB^ju\|_\sigma^2.
\end{equation}
For $r\ge m_0$, vanishing of this nonnegative sum implies $u=0$
by (H2). Since $N_r(h)$ is self-adjoint in finite dimensions,
$\lambda_{\min}(N_r(h))>0$. Define, independently of $r$,
\begin{equation}\label{eq:kmdef}
\kappa_{\mathrm{mac},h}:=
\inf_{u\in\mathcal K_0\setminus\{0\}}
\frac{\langle u,N_{m_0}(h)u\rangle_\sigma}{\|u\|_\sigma^2}
=\lambda_{\min}(N_{m_0}(h)),\qquad
\kappa_{\mathrm{mac}}:=\kappa_{\mathrm{mac},1}.
\end{equation}
An orthonormal eigenbasis $N_{m_0}(h)e_k=\lambda_ke_k$ gives
\begin{equation}\label{eq:wlaw3}
\frac{\langle u,N_{m_0}(h)u\rangle_\sigma}{\|u\|_\sigma^2}
=\frac{\sum_k\lambda_k|c_k|^2}{\sum_k|c_k|^2}
\ge\lambda_{\min}(N_{m_0}(h)).
\end{equation}
This proves \eqref{eq:maccoe0} and \eqref{eq:maccoeh}. For $r\ge m_0$
we use only $N_r(h)\succeq N_{m_0}(h)$ and
$\kappa_r(h)\ge\kappa_{\mathrm{mac},h}$; equality for $r>m_0$
is not required and need not hold.
\end{proof}

\begin{corollary}
Assume $P_0AP_0\equiv 0$ and there is a positive constant $\nu$ such that 
\begin{align}\label{eq:poiine}
\|AP_0F\|_{\sigma}^2 \ge \nu \|P_0F\|^2_\sigma.
\end{align}
for all $F\in\mathcal H_0$.
Then, the system satisfies the finite observation depth (H2) with the observation depth $m_0=1$. 
\end{corollary}

\begin{proof}
By \eqref{eq:poiine}, we have
\begin{align}
\|P_1AP_0P_0F \|_\sigma^2 = \|P_0AP_0F + P_1AP_0F\|_\sigma^2 = \|AP_0F\|_\sigma^2 \ge \nu\|P_0F\|^2_\sigma
\end{align}
for all $F\in\mathcal H_0$. Then, 
\begin{align*}
\|Cu\|_{\sigma}^2 \ge \nu \|u\|_\sigma^2
\end{align*}
for all $u\in\mathcal K_0.$ This implies $\ker C=\{0\}$. 
\end{proof}

\section{Proof of Theorem~\ref{thm:main}}
\setcounter{equation}{0}
For \(\tau>0\), define the Gramian
\begin{equation}\label{eq:conop}
 G_\tau
 :=\int_0^\tau e^{sB^*}C^*Ce^{sB}\, ds
 :\mathcal K_0\to\mathcal K_0.
\end{equation}
Since \(B\) is anti-Hermitian, i.e., \(B^*=-B\), the semigroup \(e^{sB}\) is unitary on \(\mathcal K_0\).

\begin{proposition}\label{prop:conide}
For every \(u\in\Kcal_0\),
\begin{equation}\label{eq:conide}
\langle G_\tau u,u\rangle_\sigma
=\int_0^\tau\|Ce^{sB}u\|^2_\sigma\, ds.
\end{equation}
Consequently, \(G_\tau=G_\tau^*\ge0\).
\end{proposition}

\begin{proof}
We set \(H_s:=Ce^{sB}\). Observe that
\[
 H_s^*=e^{sB^*}C^*,
 \qquad
 G_\tau=\int_0^\tau H_s^*H_s\,ds.
\]
Then, we have 
\begin{align}\label{eq:conide1}
\langle G_\tau u,u\rangle_\sigma = \Bigl\langle\int_0^\tau H_s^*H_s u\, ds, \, u\Bigr\rangle_\sigma = \int_0^\tau\langle H_s^*H_su,\,u\rangle_\sigma\, ds
\end{align}
Here, we use the property of the Bochner integral through the inner product. Thus, this gives
\[
 \langle G_\tau u,u\rangle_\sigma
 =\int_0^\tau\langle H_su,H_su\rangle_\sigma\, ds.
\]
\end{proof}

\begin{proposition}\label{prop:strcon}
Under the finite observation depth (H2), the operator $G_\tau$ is {strictly positive} for every $\tau>0$, i.e.,
\[
 G_\tau>0\quad\text{on }\mathcal K_0.
\]
\end{proposition}

\begin{proof}
Suppose $\langle G_\tau u,u\rangle_\sigma=0$. By
Proposition~\ref{prop:conide}, the continuous nonnegative function
$s\mapsto\|Ce^{sB}u\|_\sigma^2$ has zero integral, hence vanishes
at every point of $[0,\tau]$. The analytic function $k(s)=Ce^{sB}u$
is therefore zero on this interval and
\begin{equation}\label{eq:grkapo}
k^{(j)}(0)=CB^ju=0,\qquad j\ge0.
\end{equation}
Assumption (H2) implies $u=0$. Thus $G_\tau$ is positive definite.
In finite dimensions its continuous quadratic form attains a strictly
positive minimum on the unit sphere, so $\kappa_\tau>0$.
\end{proof}

For an integer \(r\ge1\), let \(J^{(r)}\) be the matrix indexed by
\(0\le i,j\le r-1\),
\begin{equation}\label{eq:polyma}
 J^{(r)}_{ij}
 :=\frac{1}{i!j!(i+j+1)}.
\end{equation}
Define
\begin{align}\label{eq:crcr}
 c_r:=\lambda_{\min}(J^{(r)}),
 \qquad
 C_r:=\lambda_{\max}(J^{(r)})
\end{align}
where $\lambda_{\min}(X)$ is the smallest eigenvalue of $X$ and $\lambda_{\max}(X)$ is the biggest eigenvalue of $X$.

\begin{lemma}
The matrix $J^{(r)}$ is strictly positive. In addition, the eigenvalues are positive, so $c_r$ and $C_r$ are positive.
\end{lemma}

\begin{proof}
Consider the polynomial 
\[
p(t) := \sum_{j=0}^{r-1} \frac{z_j}{j!}t^j, \quad z=(z_0,\ldots,z_{r-1})\in \mathbb C^{r}.
\]
Observe that
\begin{align} \label{eq:pocrpo}
\int_0^1 \overline{p(t)}p(t) \,dt = \int_0^1 \sum_{i,j=0}^{r-1} \frac{\bar{z}_iz_j}{i!j!}t^{i+j} \,dt = \sum_{i,j=0}^{r-1} \bar{z}_i \frac{1}{i!j!(i+j+1)}z_j.
\end{align}
Suppose that $z\in\mathbb{C}^r$ such that 
\begin{align*}
z^\dagger J^{(r)}z=\sum_{i,j=0}^{r-1} \bar{z}_i \frac{1}{i!j!(i+j+1)}z_j = 0.
\end{align*}
This implies $p(t)\equiv 0$. Then, $z_j=0$ for $j=0,\ldots,r-1$. Therefore, $J^{(r)}$ is a stricitly positive matrix.
\end{proof}

\begin{lemma}\label{lem:polequ}
Let \(y_0,\dots,y_{r-1}\) lie in an arbitrary complex Hilbert space \(\mathcal Y\).
Then
\begin{equation}\label{eq:polyequ}
c_r\sum_{j=0}^{r-1}\norm{y_j}_{\mathcal Y}^2 \le \int_0^1\Bigl\|\sum_{j=0}^{r-1}\frac{t^j}{j!}y_j\Bigr\|_{\mathcal Y}^2 \,dt \le C_r\sum_{j=0}^{r-1}\norm{y_j}_{\mathcal Y}^2.
\end{equation}
\end{lemma}

\begin{proof}
Expanding the squared norm and integrating gives
\begin{equation}\label{eq:matcal}
\int_0^1\Bigl\|\sum_{j=0}^{r-1}\frac{t^j}{j!}y_j\Bigr\|^2\,dt
=\sum_{i,j=0}^{r-1}J^{(r)}_{ij}\langle y_i,y_j\rangle_{\mathcal Y}.
\end{equation}
Choose a real orthogonal matrix $Q$ such that
$J^{(r)}=Q\operatorname{diag}(\lambda_0,\ldots,\lambda_{r-1})Q^T$,
and put $z_l=\sum_iQ_{il}y_i$. The right-hand side is
$\sum_l\lambda_l\|z_l\|^2$. Orthogonality gives
$\sum_l\|z_l\|^2=\sum_i\|y_i\|^2$, even when $\mathcal Y$
is infinite dimensional. Bounding each $\lambda_l$ between $c_r$
and $C_r$ proves the claim.
\end{proof}

Assume that \(B\) satisfies a monic polynomial relation of degree \(r\),
\begin{equation}\label{eq:annpol}
 B^r+\beta_{r-1}B^{r-1}+\cdots+\beta_1B+\beta_0I=0.
\end{equation}
One may always take \(r\le\dim\mathcal K_0\), for instance the degree of the minimal polynomial.
For every \(k\ge r\), choose the coefficients given by the remainder of $z^k$ modulo the fixed monic polynomial in \eqref{eq:annpol}, so that
\begin{equation}\label{eq:pored}
 B^k=\sum_{j=0}^{r-1}\gamma_{k,j}B^j.
\end{equation}

\begin{lemma}
Define the following series
\begin{equation}\label{eq:kbdef}
K:=\sum_{k=r}^{\infty}\frac{1}{k!} \left(\sum_{j=0}^{r-1}|\gamma_{k,j}|^2\right)^{1/2}.
\end{equation}
Then, $K$ is a finite number. Note that the finitie constant $K$ depends on the system.
\end{lemma}
 
\begin{proof}

We set 
\begin{align}
\alpha := \max_{0\le j \le r-1} |\beta_j| ,\quad \alpha_k:=\max_{0\le j \le r-1} |\gamma_{k,j}|.
\end{align}
Observe that
\begin{align}
B^{k+1}=&B(B^k) = B\Bigl(\sum_{j=0}^{r-1}\gamma_{k,j}B^j\Bigr) \nonumber \\
=&\gamma_{k,r-1}B^r+\sum_{j=0}^{r-2}\gamma_{k,j}B^{j+1} \nonumber \\
=&-\sum_{j=0}^{r-1} \beta_j\gamma_{k,r-1} B^j + \sum_{j=0}^{r-2}\gamma_{k,j}B^{j+1} \nonumber \\
=& -\beta_{0}\gamma_{k,r-1}I + \sum_{j=1}^{r-1} (-\beta_j\gamma_{k,r-1}+\gamma_{k,j-1})B^{j}.
\end{align}
Then, we have the following relation.
\begin{align}\label{eq:rrelak}
\gamma_{k+1,0} = -\beta_0\gamma_{k,r-1}, \qquad \gamma_{k+1,j} = -\beta_j\gamma_{k,r-1}+\gamma_{k,j-1} \quad \text{for }j=1,\ldots,r-1.
\end{align}
By \eqref{eq:rrelak}, 
\begin{align}
|\gamma_{k+1,j}|\le |\beta_j|\,|\gamma_{k,r-1}|+|\gamma_{k,j-1}|\le\alpha \alpha_{k} + \alpha_k = (\alpha+1)\alpha_k
\end{align}
for $j=1,\ldots,r-1$. Similarly, $|\gamma_{k+1,0}|\le \alpha \alpha_k$. Then, we have 
\begin{align}
\alpha_{k+1} \le (\alpha+1)\alpha_k \le (\alpha+1)^{k-r+1}\alpha, \quad k\ge r,\qquad \alpha_r=\alpha.
\end{align}
Thus, we can estimate $K$ as followed:
\begin{align}\label{eq:kconlc}
K = \sum_{k=r}^{\infty}\frac{1}{k!} \left(\sum_{j=0}^{r-1}|\gamma_{k,j}|^2\right)^{1/2} \le \sum_{k=r}^{\infty}\frac{\sqrt{r}}{k!}\alpha_k \le \alpha\sqrt{r} \sum_{k=r}^{\infty} \frac{(1+\alpha)^{k-r}}{k!} \le \frac{\alpha \sqrt{r}}{(1+\alpha)^r} e^{1+\alpha}.
\end{align}

\end{proof}

For \(0<s\le1\), set
\begin{equation}\label{eq:weigj}
H_s(u)^2 :=\sum_{j=0}^{r-1}s^{2j}\bigl\|CB^ju\bigr\|_{\mathcal Y}^2
\end{equation}
where $\|.\|_{\mathcal Y}$ is the Hilbert $\mathcal Y$ norm. Here, $\mathcal Y=\mathcal H_\sigma$.
Observe that
\begin{align}\label{eq:dedeco}
Ce^{s\tau B}u =\sum_{j=0}^{r-1}\frac{\tau^j}{j!}s^jCB^ju+R_s(\tau).
\end{align}
Then, we need the following quantitative estimate. 
The similar estimate was established in \cite{Sim26}, but for the reader's convenience, we provide a more detailed derivation here.

\begin{lemma}\label{lem:remest}
For \(0<s\le1\),
\begin{equation}\label{eq:remest}
 \|R_s\|_{L^2(0,1;\mathcal Y)}
 \le K\,s\,H_s(u).
\end{equation}
\end{lemma}

\begin{proof}
Observe that
\begin{align*}
\|R_s\|_{L^2(0,1;\mathcal Y)} =& \Biggl(\int_0^1 \Bigl\|\sum_{k=r}^\infty \frac{\tau^k}{k!}s^k CB^k u\Bigr\|_{\mathcal Y}^2\,d\tau\Biggr)^{\frac12} \le \sum_{k=r}^\infty \frac{1}{k!}\Biggl(\int_0^1 \tau^{2k} \, \|s^kCB^ku\|_{\mathcal Y}^2 \,d\tau\Biggr)^{\frac12}\\
\le & \sum_{k=r}^\infty \frac{\|s^kCB^ku\|_{\mathcal Y}}{k!}\Bigl(\int_0^1 \tau^{2k} \, d\tau\Bigr)^{\frac12} = \sum_{k=r}^\infty \frac{1}{\sqrt{2k+1}k!}\bigl\|s^kCB^ku\bigr\|_{\mathcal Y} \\
\le & \sum_{k=r}^{\infty}\frac{1}{k!}\bigl\|s^kCB^ku\bigr\|_{\mathcal Y}.
\end{align*}
By \eqref{eq:pored},
\begin{align*}
\|R_s\|_{L^2(0,1;\mathcal Y)}
&\le\sum_{k=r}^{\infty}\frac{1}{k!}\bigl\|s^kCB^ku\bigr\|_{\mathcal Y}\\
&\le\sum_{k=r}^{\infty}\frac{1}{k!}\sum_{j=0}^{r-1}|\gamma_{k,j}|s^{k-j}\bigl\|s^jCB^ju\bigr\|_{\mathcal Y}.
\end{align*}
Since \(k\ge r\), \(j\le r-1\), and \(0<s\le1\), one has
\(s^{k-j}\le s\le1\).  
By the Cauchy-Schwarz inequality, 
\begin{align*}
\sum_{k=r}^{\infty}\frac{1}{k!}\sum_{j=0}^{r-1}|\gamma_{k,j}|s^{k-j}\bigl\|s^jCB^ju\bigr\|_{\mathcal Y} \le& s\,\sum_{k=r}^\infty \frac{1}{k!} \Biggl(\sum_{j=0}^{r-1}|\gamma_{k,j}|^2\Biggr)^{\frac12} \, \Biggl(\sum_{j=0}^{r-1}\|s^jCB^ju\|_{\mathcal Y}^2\Biggr)^{\frac12}\\
\le&s \, K\, H_s(u).
\end{align*}
Then, we obtain \eqref{eq:remest}.
\end{proof}

We now show that the good terms obtained above are indeed equivalent to the energy norm.

\begin{theorem}
\label{thm:smtm}
Assume (H2) and let $r$ be as in \eqref{eq:annpol}.
Then $r\ge m_0$: if $CB^ju=0$ for $j<r$, polynomial reduction
implies this for every $j\ge0$, so $u=0$.  
Define
\begin{equation}\label{eq:h0def}
\iota:=\min\left\{1,\frac{\sqrt{c_r}}{2K}\right\}.
\end{equation}
Note that if \(K=0\), we set \(\iota=1\).  
For every \(0<s\le \iota\) and \(u\in\mathcal K_0\),
\begin{equation}\label{eq:smtr}
\frac{c_r}{4}\sum_{j=0}^{r-1}s^{2j+1}\|CB^ju\|_\sigma^2\le\langle G_su,u\rangle_\sigma\le\left(\sqrt{C_r}+\iota K\right)^2\sum_{j=0}^{r-1}s^{2j+1}\|CB^ju\|_\sigma^2.
\end{equation}
Consequently,
\begin{equation}\label{eq:kanow}
\kappa_s:=\lambda_{\min}(G_s)\ge \frac{c_r}{4}\,s\,\kappa_{\mathrm{mac},s}.
\end{equation}
Here, $c_r$ and $C_r$ are defined in \eqref{eq:crcr}. In particular,
since $s\le1$,
\begin{equation}\label{eq:smallpower}
\kappa_s\ge\frac{c_r\kappa_{\mathrm{mac},1}}4\,s^{2m_0-1},
\qquad 0<s\le\iota.
\end{equation}
Indeed $s^{2j}\ge s^{2m_0-2}$ for $0\le j<m_0$.
\end{theorem}

\begin{proof}
Apply Lemma~\ref{lem:polequ} with \(y_j=s^jCB^ju\) with $\mathcal Y=\mathcal H_\sigma$. 
Then, we can get 
\begin{align*}
\sqrt{c_r}H_s(u) \le \Biggl(\int_0^1\Bigl\|\sum_{j=0}^{r-1}\frac{\tau^j}{j!}s^jCB^ju\Bigr\|_{\sigma}^2 \,d\tau\Biggr)^{\frac12} \le \sqrt{C_r}H_s(u).
\end{align*}
By Lemma~\ref{lem:remest}, the remainder norm $\|R_s\|_{L^2(0,1;\mathcal H_\sigma)}$ is at most \(K sH_s(u)\).  
By Proposition~\ref{prop:conide},
\begin{align*}
\langle G_s u, u\rangle_\sigma = \int_0^s \|Ce^{\zeta B}u\|_\sigma^2 \, d\zeta = s \int_0^1\|Ce^{s\tau B}u\|_\sigma^2\,d\tau.
\end{align*}
Set 
\begin{align*}
Ce^{s\tau B}u = W_s(\tau) + R_s(\tau)
\end{align*}
where $R_s(\tau)$ is in \eqref{eq:dedeco}. By the triangle inequality, 
\begin{align*}
\|W_s(.)+R_s(.)\|_{L^2(0,1;\mathcal H_\sigma)} \ge& \|W_s(.)\|_{L^2(0,1;\mathcal H_\sigma)} - \|R_s(.)\|_{L^2(0,1;\mathcal H_\sigma)}\\
&\ge \sqrt{c_r}H_s(u) - K s H_s(u) = (\sqrt{c_r}-Ks)H_s(u).
\end{align*}

For \(s\le \iota\), we obtain the following inequality.
\begin{align}
\|W_s(.)+R_s(.)\|_{L^2(0,1;\mathcal H_\sigma)} \ge \frac{\sqrt{c_r}}{2}H_s(u).
\end{align}
For the other direction, 
\begin{align}
\|W_s(.)+R_s(.)\|_{L^2(0,1;\mathcal H_\sigma)} \le \|W_s(.)\|_{L^2(0,1;\mathcal H_\sigma)} + \|R_s(.)\|_{L^2(0,1;\mathcal H_\sigma)} \le (\sqrt{C_r}+K\iota)H_s(u).
\end{align}
Therefore, we obtain \eqref{eq:smtr}. In addition, taking the infimum over unit vectors, we can get \eqref{eq:kanow}.
\end{proof}

Define
\begin{equation}\label{eq:comdef}
S_\tau:=\int_0^\tau\left(1-\frac{s}{\tau}\right)e^{sB^*}C^*Ce^{sB}\, ds.
\end{equation}
Then \(S_\tau=S_\tau^*\ge0\).

\begin{lemma}\label{lem:cpid}
For every \(\tau>0\),
\begin{equation}\label{eq:cpid}
 C^*C+B^*S_\tau+S_\tau B=\frac{1}{\tau}G_\tau.
\end{equation}
If \(\kappa_\tau=\lambda_{\min}(G_\tau)>0\), then
\begin{align}\label{eq:ccbsts}
C^*C+B^*S_\tau+S_\tau B\ge\frac{\kappa_\tau}{\tau} I \quad\text{on }\Kcal_0.
\end{align}
Moreover,
\begin{equation}\label{eq:sbou}
 s_\tau:=\|S_\tau\|_{\mathrm{op}}
 \le\frac{\tau}{2}\phi_c^2.
\end{equation}
Here, $\phi_c:=\|C\|_{\mathrm{op}}$.
\end{lemma}

\begin{proof}
Let \(\Lambda(s)=e^{sB^*}C^*Ce^{sB}\).  
Then \(\Lambda'(s)=B^*\Lambda(s)+\Lambda(s)B\).  
By the integration by parts,
\begin{align*}
 B^*S_\tau+S_\tau B &= \int_0^\tau\left(1-\frac{s}{\tau}\right)\Bigl(B^*e^{sB^*}C^*Ce^{sB}+e^{sB^*}C^*Ce^{sB}B\Bigr)\, ds.
\\
 &=\int_0^\tau\left(1-\frac{s}{\tau}\right)\Lambda'(s)\,ds\\
 &=-\Lambda(0)+\frac1\tau\int_0^\tau \Lambda(s)\,ds
 =-C^*C+\frac1\tau G_\tau.
\end{align*}
This proves \eqref{eq:cpid}.  Since \(B^*=-B\),
\(e^{sB}\) is unitary, and therefore, we get \eqref{eq:sbou}, i.e.
\begin{align*}
\|S_\tau\|_{\mathrm{op}} \le \phi_c^2\int_0^\tau\left(1-\frac{s}{\tau}\right)\,ds =\frac{\tau \phi_c^2}{2}.
\end{align*}
By the similar argument of \eqref{eq:wlaw3}, we can obtain \eqref{eq:ccbsts}.
\end{proof}

For \(F=u+g\in\Hcal_0\) and \(\varepsilon>0\), define the modified energy functional
\begin{equation}\label{eq:modene}
 \mathcal E_{\varepsilon,\tau}(F)
 :=\frac12\|F\|_\sigma^2
 +\varepsilon\operatorname{Re}\langle Cu,\,g\rangle_\sigma
 +\varepsilon\langle S_\tau u,\,u\rangle_\sigma.
\end{equation}
Observe that
\begin{align}\label{eq:imp33t}
|\operatorname{Re}\langle Cu,\,g\rangle_\sigma| \le\frac{\phi_c}{2}(\|u\|_\sigma^2+\|g\|_\sigma^2), \qquad |\langle S_\tau u,\,u\rangle_\sigma| \le s_\tau\|u\|_\sigma^2.
\end{align}
by the Cauchy-Schwarz inequality.
Denote that
\begin{equation}\label{eq:mede}
\varphi_{\tau}:=\frac{\phi_c}{2}+s_\tau.
\end{equation}
By \eqref{eq:imp33t}, we obtain
\begin{equation}\label{eq:eneeq}
 \left(\frac12-\varepsilon \varphi_\tau\right)\|F\|_\sigma^2
 \le\mathcal E_{\varepsilon,\tau}(F)
 \le
 \left(\frac12+\varepsilon \varphi_\tau\right)\|F\|_\sigma^2.
\end{equation}

The following calculation records every term that enters the final rate.

\begin{lemma}\label{lem:enevav}
Let \(F=(u,g)\) solve \eqref{eq:maineq1} and \eqref{eq:maineq2}.  Then
\begin{align}
 \frac{d}{dt}\mathcal E_{\varepsilon,\tau}(F)
 =&-\langle Dg,g\rangle_\sigma
 -\varepsilon\langle (C^*C+B^*S_\tau+S_\tau B)u,\,u\rangle_\sigma
 +\varepsilon\|C^*g\|_\sigma^2
 \nonumber\\
 &-\varepsilon\operatorname{Re}\langle CBu,g\rangle_\sigma
 -\varepsilon\operatorname{Re}\langle Cu,Eg\rangle_\sigma
 -\varepsilon\operatorname{Re}\langle Cu,Dg\rangle_\sigma
 +2\varepsilon\operatorname{Re}\langle S_\tau u,C^*g\rangle_\sigma.
 \label{eq:exed1}
\end{align}
\end{lemma}

\begin{proof}
The basic energy satisfies
\[
 \frac12\frac{d}{dt}\|F\|_\sigma^2=-\langle Dg,g\rangle_\sigma;
\]
the Hamiltonian and off-diagonal terms cancel by skew-adjointness.  
Recall that 
\[
u_t=-Bu+C^*g, \qquad g_t=-Cu-Eg-Dg.
\]
Then, we can get 
\begin{align*}
 \frac{d}{dt}\operatorname{Re}\langle Cu,g\rangle
 =&-\|Cu\|_\sigma^2+\|C^*g\|_\sigma^2
 -\operatorname{Re}\langle CBu,g\rangle_\sigma\\
 &-\operatorname{Re}\langle Cu,Eg\rangle_\sigma-\operatorname{Re}\langle Cu,Dg\rangle_\sigma,
\end{align*}
while
\[
 \frac{d}{dt}\langle S_\tau u,u\rangle_\sigma
 =-\langle(B^*S_\tau+S_\tau B)u,\,u\rangle_\sigma
 +2\operatorname{Re}\langle S_\tau u,\,C^*g\rangle_\sigma.
\]
Adding the identities proves \eqref{eq:exed1}.
\end{proof}

Define the retained mixed-term constant
\begin{equation}\label{eq:mtde0}
M_\tau:=\|CB\|+\phi_c(\phi_E+\phi_D)+2s_\tau \phi_c, \quad \phi_E:=\|E\|, \quad \phi_D:=\|D|_{P_1\mathcal H_0}\|.
\end{equation}
For clarity, the mixed terms of \eqref{eq:exed1} combine exactly into
\[
\varepsilon\operatorname{Re}\langle
\{2CS_\tau+(E-D)C-CB\}u,g\rangle_\sigma.
\]
Here $E^*=-E$ changes the sign of the $E$ term when moving it
to the first argument, whereas $D^*=D$ does not. The norm of the
operator in braces is at most $M_\tau$ by the triangle inequality.
Define also the absorption constant
\begin{equation}\label{eq:rtde0}
 R_\tau
 :=\phi_c^2+\frac{\tau M_\tau^2}{2\kappa_\tau}.
\end{equation}

\begin{theorem}
\label{thm:quhyt}
Assume microscopic coercivity and finite observation depth.  Fix \(\tau>0\),
and let \(\kappa_\tau\), \(\varphi_\tau\), and \(R_\tau\) be defined above.
Choose \(\varepsilon>0\) such that
\begin{equation}\label{eq:epadty}
 \varepsilon \varphi_\tau <\frac12,
 \qquad
 \varepsilon R_\tau<\lambda_{\mathrm{mic}}.
\end{equation}
Set
\begin{align}
\xi_0(\varepsilon,\tau)&:=\frac12-\varepsilon \varphi_\tau,
\qquad \xi_1(\varepsilon,\tau):=\frac12+\varepsilon \varphi_\tau \label{eq:ents1}\\
\xi_2(\varepsilon,\tau)&:=\min\left\{\frac{\varepsilon\kappa_\tau}{2\tau},\lambda_{\mathrm{mic}}-\varepsilon R_\tau\right\}.\label{eq:ddin1}
\end{align}
Then every solution of \eqref{eq:maineq} with
\(F(0)\in\mathcal H_0\) satisfies
\begin{equation}\label{eq:ede01}
 \mathcal E_{\varepsilon,\tau}(F(t))
 \le
 \exp\left(-\frac{\xi_2(\varepsilon,\tau)}{\xi_1(\varepsilon,\tau)}t\right)
 \Ecal_{\varepsilon,\tau}(F(0)),
\end{equation}
and hence
\begin{equation}\label{eq:node13}
 \|F(t)\|_\sigma
 \le \Gamma(\varepsilon,\tau)
 e^{-\widetilde\lambda(\varepsilon,\tau)t}
 \|F(0)\|_\sigma,
\end{equation}
where
\begin{equation}\label{eq:hy2tts}
 \Gamma(\varepsilon,\tau)
 :=\sqrt{\frac{\xi_1(\varepsilon,\tau)}{\xi_0(\varepsilon,\tau)}},
 \qquad
 \widetilde \lambda(\varepsilon,\tau)
 :=\frac{\xi_2(\varepsilon,\tau)}{2\xi_1(\varepsilon,\tau)}.
\end{equation}
\end{theorem}

\begin{proof}
Using Lemma~\ref{lem:cpid} in
\eqref{eq:exed1}, microscopic coercivity, and the
operator bounds gives
\[
 \frac{d}{dt}\mathcal E_{\varepsilon,\tau}
 \le-\lambda_{\mathrm{mic}}\|g\|_\sigma^2
 +\varepsilon\Biggl(-\frac{\kappa_\tau}{\tau}\|u\|_\sigma^2
 +\phi_c^2\|g\|_\sigma^2+M_\tau\|u\|_\sigma\|g\|_\sigma\Biggr).
\]
By the Young's inequality with parameter \(\kappa_\tau/\tau\),
\[
 M_\tau\|u\|_\sigma\|g\|_\sigma
 \le\frac{\kappa_\tau}{2\tau}\|u\|_\sigma^2
 +\frac{\tau M_\tau^2}{2\kappa_\tau}\|g\|_\sigma^2.
\]
Therefore
\[
 \frac{d}{dt}\mathcal E_{\varepsilon,\tau}
 \le-\frac{\varepsilon\kappa_\tau}{2\tau}\|u\|_\sigma^2
 -\left(\lambda_{\mathrm{mic}}-\varepsilon R_\tau\right)\|g\|_\sigma^2
 \le-\xi_2(\varepsilon,\tau)\|F\|_\sigma^2.
\]
Since \(\mathcal E_{\varepsilon,\tau}\le \xi_1\|F\|_\sigma^2\),
\[
 \frac{d}{dt}\mathcal E_{\varepsilon,\tau}
 \le-\frac{\xi_2}{\xi_1}\mathcal E_{\varepsilon,\tau}.
\]
By the Gronwall's inequality and \eqref{eq:eneeq}, we obtain \eqref{eq:ede01}--\eqref{eq:node13}.
For any fixed $\tau>0$, Proposition~\ref{prop:strcon} gives
$\kappa_\tau>0$, and all constants in \eqref{eq:epadty} are finite.
For example one may take
$0<\varepsilon\le\min\{1/(4\varphi_\tau),
\lambda_{\mathrm{mic}}/(2R_\tau)\}$, omitting any constraint with
zero denominator. Hence $\xi_0,\xi_2>0$, which also completes the
proof of Theorem~\ref{thm:main} with the constants in
\eqref{eq:hy2tts}.
\end{proof}

\section{Estimation of the mixing time}
\setcounter{equation}{0}
To estimate how the mixing time depends on noise placement, we seek to express the global bound in terms of recurring local patterns. 
The preceding energy functional requires a sharp lower bound for $G_\tau$ on the full system, and such a bound becomes increasingly difficult to obtain as the system grows. We therefore introduce the following reslovent--modified energy functional and use a spectral decomposition to extend estimates for a single occurence of a pattern to the entire chain.

\subsection{Modified energy functional}

All adjoints, norms, and order inequalities in this section refer to the GNS Hilbert spaces fixed above. 
Matrix representations use orthonormal bases in the macroscopic and microscopic spaces; in these coordinates $\dagger$ represents the same adjoint as $*$. 
For observables $\|F\|_2$ below denotes $\|F\|_\sigma$; it is the normalized Hilbert--Schmidt norm when $\sigma=I/d$. 
We reserve $\|X\|_1=\operatorname{tr}|X|$ for the unnormalized trace norm. 
The physical time normalization is specified in {Theorem~\ref{prop:mixing}}.

For the remainder of this section assume $\mathcal K_0\ne\{0\}$ and put
\begin{equation}
M=C^\dagger C,\qquad
W_\tau=\frac1\tau\int_0^\tau e^{-sB}Me^{sB}\,ds.
\label{eq:fngr23}
\end{equation}
Thus
\begin{equation}
\langle u,{W_\tau u}\rangle=\frac1\tau\int_0^\tau\norm{Ce^{sB}u}^2\,ds.
\label{eq:obs345}
\end{equation}
The sign of $s$ in the conservative orbit does not affect observability.

\begin{proposition}\label{prop:positive}
In a fixed finite-dimensional system, finite observation depth is equivalent to
$W_\tau\succ0$ for every $\tau>0$, and also equivalent to
$\overline M\succ0$, where
\begin{equation}
B=\sum_\omega i\omega P_\omega,\qquad
\overline M:=\lim_{T\to\infty}W_T
=\sum_\omega P_\omega M P_\omega.
\label{eq:mean}
\end{equation}
Each $P_\omega$ projects onto the complete, possibly degenerate, eigenspace.
\end{proposition}
\begin{proof}
The limit in \eqref{eq:mean} follows by averaging each spectral block: nonzero frequencies average to zero. Moreover,
\begin{equation}
\langle u,{\overline M u}\rangle=\sum_\omega\norm{CP_\omega u}^2.
\end{equation}
If this is zero, then 
\begin{align*}
CB^j u=&C\Bigl(\sum_{\omega}i\omega P_\omega\Bigr)^ju \\
=&\sum_\omega(i\omega)^j CP_\omega u=0
\end{align*} 
for every $j$.
Conversely,
$P_\omega=\prod_{\nu\ne\omega}(B-i\nu I)/(i\omega-i\nu)$ is
a polynomial in $B$, so a vector annihilated by every $CB^j$ is
annihilated by every $CP_\omega$. Together with
$W_\tau=G_\tau/\tau$ and Proposition~\ref{prop:strcon}, this proves
both finite-window equivalences, including the converse when (H2)
fails.
\end{proof}

Let $\mathcal P_B(X)=\sum_\omega P_\omega X P_\omega$.
Define the self-adjoint operator $S_0$ by
\begin{equation}
[S_0,B]=\overline M-M,\qquad \mathcal P_B(S_0)=0.
\label{eq:compen}
\end{equation}
It exists uniquely with this normalization, since
\begin{equation}
P_\omega S_0P_\nu=
\begin{cases}
-P_\omega M P_\nu/[i(\nu-\omega)],&\omega\ne\nu,\\
0,&\omega=\nu.
\end{cases}\label{eq:stcms}
\end{equation}
Frequency degeneracies are included in the complete projections $P_\omega$.
Taking adjoints of the $(\omega,\nu)$ block in \eqref{eq:stcms}
gives the $(\nu,\omega)$ block, so $S_0$ is self-adjoint.
The commutator determines all unequal-frequency blocks uniquely;
the normalization $\mathcal P_B(S_0)=0$ determines the others.
The same operator is obtained from time integrals:
\begin{equation}
S_0=\lim_{\tau\to\infty}\left[
\int_0^\tau(1-s/\tau)e^{-sB}Me^{sB}\,ds
-\frac\tau2\overline M\right].\label{eq:cplim}
\end{equation}
Observe that
\begin{align*}
P_\omega e^{-sB}Me^{sB}P_\nu = e^{i(\nu-\omega)s}P_\omega MP_\nu.
\end{align*}
Then, we have
\begin{align*}
P_\omega S_\tau P_\omega = \frac{\tau}{2}P_\omega MP_\omega
\end{align*}
and
\begin{align*}
P_\omega S_\tau P_\nu =& \int_0^\tau \bigl(1-\frac{s}{\tau}\bigr)e^{i(\nu-\omega)s} P_\omega MP_\nu ds \\
=& \frac{e^{i(\nu-\omega)\tau}-1}{i(\nu-\omega)}P_\omega MP_\nu - \frac{1}{\tau}\Bigl(\frac{\tau e^{i(\nu-\omega)\tau}}{i(\nu-\omega)}+\frac{e^{i(\nu-\omega)\tau}-1}{(\nu-\omega)^2}\Bigr)P_\omega MP_\nu\\
=& -\frac{1}{i(\nu-\omega)}P_\omega MP_\nu -\frac{e^{i(\nu-\omega)\tau}-1}{\tau(\nu-\omega)^2}P_\omega MP_\nu
\end{align*}
Indeed, equal-frequency blocks cancel, and the coefficient at frequency $\nu-\omega\ne0$ tends to $-1/[i(\nu-\omega)]$.
The subtracted term commutes with $B$ and thus leaves the compensating commutator unchanged. 
$S_0$ need not be positive.

Assume the observation depth condition. For $\alpha\ge0$ set
\begin{equation}
R_\alpha=(\alpha I+\overline M)^{-1},\qquad
T_\alpha=CR_\alpha,\qquad
S_\alpha=\operatorname{sym}(R_\alpha S_0),\qquad
G_\alpha=\overline M R_\alpha,
\label{eq:reobj2}
\end{equation}
where $\operatorname{sym} X=(X+X^\dagger)/2$. The choice $\alpha=0$ is valid because
$\overline M\succ0$. Since $[\overline M,B]=[R_\alpha,B]=0$,
\[
[S_\alpha,B]
=\operatorname{sym}(R_\alpha[ S_0,B])
=\operatorname{sym}(R_\alpha\overline M-R_\alpha M),
\qquad
\operatorname{sym}(T_\alpha^\dagger C)=\operatorname{sym}(R_\alpha M).
\]
Adding these equalities gives
\begin{equation}
[S_\alpha,B]+\operatorname{sym}(T_\alpha^\dagger C)=G_\alpha\succ0.
\label{eq:cmstid}
\end{equation}

For $x=(u,g)$, define
\begin{align}
\mathcal E_{\alpha,\varepsilon}(u,g)
&=\frac12(\| u\|^2+\| g\|^2)
+\varepsilon\operatorname{Re}\langle {T_\alpha u},{g}\rangle+\varepsilon\langle u,{S_\alpha u}\rangle
=\frac12\langle x,{\mathsf H x}\rangle,\label{eq:modien}\\
\mathsf H&=I+\varepsilon H_1,\qquad
H_1=\begin{pmatrix}2S_\alpha&T_\alpha^\dagger\\T_\alpha&0\end{pmatrix}.
\end{align}
Resolvent-based cross terms are used in hypocoercive estimates
\cite{Fa25}. In the present notation, when $B=0$ one has
$\overline M=M$ and $S_0=0$, so \eqref{eq:modien} reduces to
$\tfrac12\| x\|^2+\varepsilon\operatorname{Re}\langle{C(\alpha I+M)^{-1}u},{g}\rangle$.
The compensator in \eqref{eq:cmstid} accommodates $B\ne0$.

\begin{theorem}[Quantitative energy estimate]\label{thm:energy}
Define
\begin{equation}
U_\alpha=CR_\alpha C^\dagger,\qquad
K_\alpha=2CS_\alpha+(E-D)T_\alpha-T_\alpha B.
\label{eq:crbl22}
\end{equation}
Then along \eqref{eq:maineq},
\begin{equation}
\mathcal E'=-\langle x,{\mathsf R x}\rangle,\qquad
\mathsf R=-\frac12(\mathsf L^\dagger\mathsf H+\mathsf H\mathsf L)
=\begin{pmatrix}
\varepsilon G_\alpha&-\varepsilon K_\alpha^\dagger/2\\
-\varepsilon K_\alpha/2&D-\varepsilon U_\alpha
\end{pmatrix}\label{eq:disspm}
\end{equation}
where 
\begin{equation}
\mathsf L:=
\begin{pmatrix}-B&C^\dagger\\-C&-E-D\end{pmatrix}.
\end{equation}
Put $h=\norm{H_1}$, $a=\lambda_{\min}(G_\alpha)$, and
\begin{equation}
q_\alpha=\norm{D^{-1/2}\left(U_\alpha+
\tfrac12 K_\alpha G_\alpha^{-1}K_\alpha^\dagger\right)D^{-1/2}}.
\end{equation}
If $\varepsilon>0$ satisfies
\begin{equation}
\varepsilon h\le\frac12,\qquad
\varepsilon q_\alpha\le\frac12,\label{eq:epco2w}
\end{equation}
then
\begin{equation}
\frac12 I\preceq\mathsf H\preceq\frac32 I,\qquad
\mathsf R\succeq\operatorname{diag}(\varepsilon G_\alpha/2,D/2)
\succeq\lambda\mathsf H,
\quad \lambda=\frac{\min\{\varepsilon a,\lambda_{\mathrm{mic}}\}}3.
\label{eq:rate}
\end{equation}
Consequently,
\begin{equation}
\|{e^{s\mathsf L}F}\|_2\le\sqrt3\,e^{-\lambda s}\| F\|_2,
\qquad F\in\mathcal H_0.\label{eq:cin2tr}
\end{equation}
\end{theorem}
\begin{proof}
All adjoints in this computation are GNS adjoints in orthonormal
coordinates. The block product is
\[
\mathsf H\mathsf L=
\begin{pmatrix}
-B-\varepsilon(2S_\alpha B+T_\alpha^\dagger C)
&
C^\dagger+\varepsilon\{2S_\alpha C^\dagger-T_\alpha^\dagger(E+D)\}\\
-C-\varepsilon T_\alpha B
&
-E-D+\varepsilon T_\alpha C^\dagger
\end{pmatrix}.
\]
The upper-left block of $-\operatorname{sym}(\mathsf H\mathsf L)$
is $\varepsilon([S_\alpha,B]+\operatorname{sym}(T_\alpha^\dagger C))$,
since $B^\dagger=-B$. In the lower-left block the two terms of order
zero cancel. The term of order $\varepsilon$ is
$-\varepsilon\{2CS_\alpha+(E-D)T_\alpha-T_\alpha B\}/2$,
using $E^\dagger=-E$. The lower-right block is
$D-\varepsilon T_\alpha C^\dagger$, since
$T_\alpha C^\dagger=CR_\alpha C^\dagger=U_\alpha$ is self-adjoint.
This gives \eqref{eq:disspm} by \eqref{eq:cmstid}.

For $x=(u,z)$ the off-diagonal contribution to
$\langle x,\mathsf R x\rangle$ is
$-\varepsilon\operatorname{Re}\langle K_\alpha u,z\rangle$.
Apply Cauchy--Schwarz to $G_\alpha^{1/2}u$ and
$G_\alpha^{-1/2}K_\alpha^\dagger z$.
Then
\begin{equation}
\left|\operatorname{Re}\langle K_\alpha u,z\rangle\right|
\le\tfrac12\langle u,G_\alpha u\rangle
+\tfrac12\langle z,K_\alpha G_\alpha^{-1}K_\alpha^\dagger z\rangle.
\end{equation}
The positive operator
$U_\alpha+\tfrac12K_\alpha G_\alpha^{-1}K_\alpha^\dagger$
is bounded above by $q_\alpha D$ by the definition of $q_\alpha$ and
congruence by $D^{1/2}$. Hence the fast block in the quadratic-form
lower bound is at least $(1-\varepsilon q_\alpha)D\succeq D/2$.
The remaining slow block is $\varepsilon G_\alpha/2$.
Independently, $\varepsilon h\le1/2$ gives
$I/2\preceq\mathsf H\preceq3I/2$. Therefore, with
$m=\min\{\varepsilon a,\lambda_{\mathrm{mic}}\}$,
\[
\mathsf R\succeq \tfrac12m I\succeq \tfrac13m\,\mathsf H.
\]
Since $\mathcal E=\langle x,\mathsf H x\rangle/2$, this gives
$\mathcal E'\le-2\lambda\mathcal E$. Integrating and comparing the two
norms yields \eqref{eq:cin2tr}.
\end{proof}

\subsection{Schr\"odinger-picture formulation}

\begin{theorem}[Trace-distance mixing in the Schr\"odinger picture]\label{prop:mixing}
Let $d\ge2$ and let $T_t=e^{t\mathcal L}$ be a quantum Markov
semigroup on observables with faithful stationary density matrix $\sigma$.
Write $T_{t,*}=e^{t\mathcal L_*}$ for its Schr\"odinger semigroup, the
Hilbert--Schmidt adjoint with respect to the unnormalized trace. Thus
$T_{t,*}\sigma=\sigma$. On $\mathcal H_0=\{F:\tr(\sigma F)=0\}$, write
$\mathcal L=J\mathsf L$ with $J>0$ and $s=Jt$. Suppose $\mathsf H\succ0$ and
\[
 \mathsf R=-\tfrac12(\mathsf L^{*}\mathsf H+\mathsf H\mathsf L)
 \succeq\lambda\mathsf H,\qquad \lambda>0,
 \qquad \kappa=\frac{\lambda_{\max}(\mathsf H)}{\lambda_{\min}(\mathsf H)},
\]
where $*$ and the operator inequalities refer to the GNS inner product.
For any initial density $\rho_0$, the state $\rho_t=T_{t,*}\rho_0$
satisfies
\begin{align}
\|(\rho_t-\sigma)\sigma^{-1/2}\|_{\rm HS}
&\le\sqrt\kappa\,e^{-J\lambda t}
       \|(\rho_0-\sigma)\sigma^{-1/2}\|_{\rm HS},
\label{eq:stateweighted}\\
\tfrac12\|\rho_t-\sigma\|_1
&\le\tfrac12\sqrt\kappa\,e^{-J\lambda t}
       \bigl[\tr(\rho_0^2\sigma^{-1})-1\bigr]^{1/2}.
\label{eq:stateinitial}
\end{align}
With $\sigma_{\min}=\lambda_{\min}(\sigma)$ and $0<\eta<1/2$, it follows that
\begin{equation}\label{eq:nontracialmix}
 t_{\mathrm{mix}}^\sigma(\eta)\le\frac{1}{J\lambda}
 \log\frac{\sqrt{\kappa(\sigma_{\min}^{-1}-1)}}{2\eta},
\end{equation}
where
\[
 t_{\mathrm{mix}}^\sigma(\eta)=\inf\left\{t\ge0:\sup_{\rho_0}
 \frac12\norm{T_{t,*}\rho_0-\sigma}_1\le\eta\right\}.
\]
In the tracial case $\sigma=I/d$ with $d=2^N$, this is the bound
\begin{equation}\label{eq:micert}
 t_{\mathrm{mix}}(\eta)\le\frac{1}{J\lambda}
 \log\frac{\sqrt{\kappa(2^N-1)}}{2\eta}.
\end{equation}
\end{theorem}

\begin{proof}
Let $R_\sigma F=F\sigma$. The GNS inner product can be written as
$\langle X,Y\rangle_\sigma=\langle X,R_\sigma Y\rangle_{\rm HS}$, so
\begin{equation}
 T_t^{*}=R_\sigma^{-1}T_{t,*}R_\sigma,\qquad
 \mathcal L^{*}=R_\sigma^{-1}\mathcal L_*R_\sigma.
\end{equation}
Here, $T_t I=I$ expresses unitality and $T_t^{*}I=I$ follows from
$T_{t,*}\sigma=\sigma$. 
These identities imply that the orthogonal complement of $I$, namely $\mathcal H_0$, is invariant under both $T_t$ and $T_t^{*}$. 
The adjoint of the restriction of $T_t$ is therefore the restriction of $T_t^{*}$. 
In particular, $T_t^{*}|_{\mathcal H_0}=e^{Jt\mathsf L^{*}}$.

Put $\rho_t=T_{t,*}\rho_0$, $\Delta_t=\rho_t-\sigma$ and
$F_t=\Delta_t\sigma^{-1}$. 
The multiplication on the right is fixed by the GNS inner product. Indeed, $\sigma F_t^\dagger=\Delta_t$ and $\langle F_t,X\rangle_\sigma=\tr(\Delta_t X)$ for every observable $X$.
In particular, $F_t$ is centered. 
Stationarity and the adjoint identity give
\[
 F_t=R_\sigma^{-1}T_{t,*}\Delta_0=T_t^{*}F_0.
\]

In GNS coordinates the adjoint generator satisfies
\[
 -\tfrac12\bigl(\mathsf L\mathsf H^{-1}+\mathsf H^{-1}\mathsf L^{*}\bigr)
 =\mathsf H^{-1}\mathsf R\mathsf H^{-1}
 \succeq\lambda\mathsf H^{-1}.
\]
Consequently, along $F_t$ in physical time, the energy $\mathcal E_*(t)=\langle F_t,\mathsf H^{-1} F_t\rangle_\sigma/2$ satisfies $\mathcal E_*'(t)\le-2J\lambda\mathcal E_*(t)$. 
The condition number of $\mathsf H^{-1}$ is $\kappa$, so integration and norm comparison yield
\[
 \norm{F_t}_\sigma\le\sqrt\kappa\,e^{-J\lambda t}\norm{F_0}_\sigma.
\]
The same estimate also follows from equality of the operator norms of the observable semigroup and its GNS adjoint on $\mathcal H_0$.
Since $F_t\sigma^{1/2}=\Delta_t\sigma^{-1/2}$, this proves \eqref{eq:stateweighted}. 

In particular the state-side energy is
$\langle\Delta_t\sigma^{-1},\mathsf H^{-1}(\Delta_t\sigma^{-1})
\rangle_\sigma/2$. The relative density may fail to be Hermitian
when $\rho_t$ and $\sigma$ do not commute; the GNS estimate holds
on the whole complex centered space.

Schatten H\"older and $\tr\sigma=1$ give
\begin{align*}
 \norm{\Delta_t}_1
 &=\norm{(F_t\sigma^{1/2})\sigma^{1/2}}_1\\
 &\le\norm{F_t\sigma^{1/2}}_{\rm HS}\norm{\sigma^{1/2}}_{\rm HS}
 =\norm{F_t}_\sigma.
\end{align*}
By cyclicity of trace and $\tr\rho_0=\tr\sigma=1$,
\begin{align*}
 \norm{F_0}_\sigma^2
 &=\tr(\Delta_0^2\sigma^{-1})=\tr(\rho_0^2\sigma^{-1})-1\\
 &\le\sigma_{\min}^{-1}\tr(\rho_0^2)-1\le\sigma_{\min}^{-1}-1.
\end{align*}
The first inequality uses $\rho_0^2\succeq0$ and
$\sigma^{-1}\preceq\sigma_{\min}^{-1}I$. The last inequality follows
from the nonnegative eigenvalues of $\rho_0$ summing to one.
The identity in the first line also gives
\eqref{eq:stateinitial} before taking the supremum. The worst-case
initial GNS square is exactly $\sigma_{\min}^{-1}-1$, attained on
a pure state in the minimum-eigenvalue eigenspace of $\sigma$.
Together these bounds give
\[
 \sup_{\rho_0}\frac12\norm{T_{t,*}\rho_0-\sigma}_1
 \le\frac{\sqrt{\kappa(\sigma_{\min}^{-1}-1)}}2e^{-J\lambda t}.
\]
Solving for the time at which the right side reaches $\eta$ proves
\eqref{eq:nontracialmix}. For $\sigma=I/d$, the GNS norm is the normalized
Hilbert--Schmidt norm, $F_t=d\rho_t-I$ and $\sigma_{\min}^{-1}-1=d-1$.
This gives \eqref{eq:micert}.
\end{proof}

\section{Depolarized Heisenberg chains}\label{sec:examples}
\setcounter{equation}{0}
\subsection{Model, projections, and observation channels}
Let $X,Y,Z$ be the Pauli matrices and $\sigma_0=I$,
$\sigma_1=X$, $\sigma_2=Y$, $\sigma_3=Z$. Consider the open chain
\begin{align}
H_N&=J\sum_{j=1}^{N-1}(X_jX_{j+1}+Y_jY_{j+1}+Z_jZ_{j+1}),
\qquad J>0,\label{eq:chainH}\\
\mathcal L F&=i[H_N,F]+\gamma\sum_{j\in S}\sum_{a=1}^3
(\sigma_a^{(j)}F\sigma_a^{(j)}-F),\qquad \gamma>0.
\label{eq:chainL}
\end{align}
Throughout this section $d=2^N$, $\sigma=I/d$, $s=Jt$,
$g=\gamma/J$, and $\|F\|_2^2=d^{-1}\operatorname{tr}(F^\dagger F)$.
In $\mathcal L/J=-(A+D)$ we take
\[
A=-i[H_N/J,\cdot],\qquad
D=g\sum_{j\in S}\sum_{a=1}^3
(\mathrm{Id}-\sigma_a^{(j)}(\cdot)\sigma_a^{(j)}).
\]
A Pauli word(e.g. $W=I\otimes X\otimes I=IXI$) with $r$ nonidentity entries on noisy sites is an
eigenvector of $D$ of eigenvalue $4gr$. Thus $P_0$ retains precisely
the words which are identity on every noisy site, and
\begin{equation}\label{eq:chainmicro}
D\succeq4gI\text{ on }P_1\mathcal H_0,\qquad DC=4gC.
\end{equation}
The second identity holds because applying $A$ once to a slow word
can create a nonidentity entry at only one noisy site.

Next, $h=XX+YY+ZZ$ has eigenvalues $1,-3$.
The norm of $[h,\cdot]$ is its spectral diameter $4$. Hence
\begin{equation}\label{eq:chainnorms}
\|A\|\le \sum_{j=1}^{N-1}\|[h_{j,j+1},\cdot]\|=4(N-1),\qquad \|B\|+\|E\|\le 2\|A\| \le 8(N-1).
\end{equation}
These estimates retain every exchange bond of the physical chain.

\subsection{Observation depth in a quiet interval}\label{subsec:peeling}
Consider an interval of $\ell$ quiet sites, with distinct noisy
neighbors at its two ends, each coupled to that interval only.
The slow(macroscopic) Hamiltonian is the internal Heisenberg Hamiltonian $H_\ell$,
$B_\ell=-i[H_\ell,\cdot]$. {Let $\Pi_j$ denote the
orthogonal projection onto Pauli words that are nonidentity at site $j$.
For an operator $v$ on the quiet interval, the coupling to a single
noisy neighbor of $j$ satisfies
\[
  \sum_{a=1}^3\|[\sigma_a^{(j)},v]\|_2^2=8\|\Pi_j v\|_2^2 .
\]
Indeed, each nonidentity one-site Pauli matrix anticommutes with exactly
two of the three axes, and the Pauli words are orthogonal. The outputs
on the two distinct noisy neighbors are orthogonal, so}
\begin{equation}\label{eq:localM}
M_\ell=C_\ell^\dagger C_\ell=8(\Pi_1+\Pi_\ell).
\end{equation}
For $\ell=1$ this means $M_1=16\Pi_1$, since there are two
distinct noisy channels.

\begin{lemma}[Removal of successive boundary layers]\label{lem:peeling}
On all local operators, the kernel of the first $n$ observations
$C_\ell,C_\ell B_\ell,\ldots,C_\ell B_\ell^{n-1}$ consists exactly
of operators which are identity on the first $n$ and last $n$ sites, until these layers cover the interval. 
Afterwards only scalar operators remain. 
On centered operators the observation depth is $m_0=\lceil\ell/2\rceil$. 
With observation at the left endpoint only, $M_\ell=8\Pi_1$ and the analogous index is $m_0=\ell$.
\end{lemma}
\begin{proof}
For two-ended observation, \eqref{eq:localM} proves the assertion for $n=1$. 
Write $\mathcal O^{(n)}$ on the full operator space. Directly from its definition,
\[
\mathcal O^{(n+1)}
=\{u\in\mathcal O^{(n)}:B_\ell u\in\mathcal O^{(n)}\}.
\]
Suppose $u$ is identity on the removed layers. 
The only terms of $B_\ell u$ which can make the last site of a removed layer nonidentity come from the bond crossing into the remaining interval.
At the left interface this term is $-i\sum_a\sigma_a^{(n)}[\sigma_a^{(n+1)},u]$; 
there is an {similar} term on the right. 
Their nonidentity entries on the two different removed-layer sites make them orthogonal, even when the remaining interval has just one site. 
Internal bonds have no such entries and cannot cancel either term. Vanishing therefore requires $[\sigma_a^{(n+1)},u]=0$ for every $a$, and similarly at the other end. 
The commutant of all three one-site Pauli matrices consists of operators which are identity at that site. 
{Conversely if these identities holds, both interface terms vanish and $B_\ell u$ belongs to the required spaces.} 
This proves the induction. 
A Pauli operator on a last uncovered site shows minimality of the depth.
The same proof using only the left interface proves the one-ended statement.
\end{proof}

\subsection{Three-spin example}\label{subsec:localcertificate}
All operators below act on the traceless three-site operator space
with normalized Hilbert--Schmidt inner product. 
Write
\[
 H_3=\sum_{a=1}^3(\sigma_1^a\sigma_2^a+\sigma_2^a\sigma_3^a),
 \qquad B_3=-i[H_3,\cdot],
 \qquad M_3=8(\Pi_1+\Pi_3).
\]
Consequently the skew-adjoint $B_3$ has frequencies $\omega\in\{0,\pm2,\pm4,\pm6\}$ and $e^{\pi B_3}=I$.
For the corresponding orthogonal projections $P_\omega$, averaging over one period gives
\[
 W_{3,\pi}=\overline M_3=\sum_\omega P_\omega M_3P_\omega .
\]

Let $P_{\mathrm c}$ project onto the center-only traceless operators $\operatorname{span}\{\sigma_2^a:a=1,2,3\}$, and put
$\Pi_{13}=\Pi_1\Pi_3$. 
On the traceless space,
\[
 M_3=8(I-P_{\mathrm c})+8\Pi_{13}.
\]
For $w\in\operatorname{ran}P_{\mathrm c}$, the commutator with each bond has squared norm $8\|w\|_2^2$ by the one-site Pauli relation.
Hence, $\|B_3w\|_2^2=16\|w\|_2^2$.
Its only possible frequencies are therefore $0,\pm6$. 
It follows that
\[
 \|P_0w\|_2^2=\tfrac59\|w\|_2^2,\qquad
 \|P_6w\|_2^2+\|P_{-6}w\|_2^2=\tfrac49\|w\|_2^2.
\]
For $\omega\ne0$ this gives $\|P_\omega P_{\mathrm c}P_\omega\|\le\frac49$, by equality of the squared norms of $P_\omega P_{\mathrm c}$ and its adjoint.
{Thus $M_3$ on a nonzero-frequency space is bounded below by $\frac{40}{9}I$.}

Let $P$ be the projection onto $P_0\operatorname{ran}P_{\mathrm c}$.
The same norm identities give $P_0P_{\mathrm c}P_0=\frac59P$.
For $w\in\operatorname{ran}P_{\mathrm c}$, $P_0 w=w+\frac{1}{36}B_3^2w$.
For $w=\sigma_2^c$, the double commutator yields
\[
 \Pi_{13} B_3^2\sigma_2^c
 =4\sum_{a\ne c}
 (\sigma_1^a\sigma_2^a\sigma_3^c
  +\sigma_1^c\sigma_2^a\sigma_3^a
  -2\sigma_1^a\sigma_2^c\sigma_3^a).
\]
Thus, $\|\Pi_{13}P_0w\|_2^2=\frac4{27}\|w\|_2^2$, so $P\Pi_{13}P=\frac4{15}P$ on $\operatorname{ran}P_{\mathrm c}$.
Set $A_0=\frac12I+\Pi_{13}$. 
This is invertible with $A_0^{-1}=2I-\frac43\Pi_{13}$, and
\[
 \tfrac59\|P A_0^{-1}P\|
 =\tfrac59\left(2-\tfrac43\cdot\tfrac4{15}\right)=\tfrac{74}{81}<1 .
\]
Since $\|A_0^{-1/2}P A_0^{-1/2}\|=\|P A_0^{-1}P\|$, this implies $A_0\succ(5/9)P$. 
For $v$ on zero frequency space,
\[
 \tfrac18\langle v,(M_3-4I)v\rangle
 =\langle v,(A_0-\tfrac59 P)v\rangle>0
 \qquad (v\ne0).
\]
Combining the frequency blocks proves $4I\prec\overline M_3\preceq16I$.
Note that using the matrix representations and the direct computations, we can obtain a sharper lower bound.

In addition, we can estimate the upper bound of $S_{0,3}$. Observe that
\[
P_\omega S_{0,3} P_\nu = -\frac{P_\omega(M_3-cI)P_\nu}{i(\nu-\omega)}, \quad (\omega\neq \nu)
\] 
and
\[
\left\|\sum_{\nu,\omega}P_\omega S_{0,3}P_\nu F\right\|^2 \le \sum_{\nu,\omega}\|P_\omega S_{0,3}P_\nu F\|^2 \le \max_{\omega}\left({\sum_{\nu\neq \omega,P_\nu F\neq0}\frac{1}{|\nu-\omega|^2}}\right)\|(M_3-cI)F\|^2.
\]
Denote that
\begin{align*}
  \mathcal C_\pm := \{F:\mathrm{tr}(F)=0,\quad RFR=\pm F\},\quad R(ABC):=CBA
\end{align*}
where $ABC$ is a Pauli word.
Here, we have the following relation:
\begin{align*}
F=|u\rangle\langle v|,\quad B_3 F = i(E_v-E_u) F.
\end{align*}
Since $R|u\rangle=r_u|u\rangle$ and $R|v\rangle=r_v|v\rangle$, 
\[
RFR = r_ur_vF.
\]
Thus,
\[
F\in\mathcal C_-: \quad F = \sum_{\omega\in\{\pm2,\pm4\}} P_\omega F, \qquad F\in\mathcal C_+: \quad F = \sum_{\omega\in\{0,\pm6\}} P_\omega F.
\]
For $F\in\mathcal C_-$, we obtain
\[
(M_3-12I)F = (8\Pi_{13} -4I -8P_c)F = 4(2\Pi_{13}-I)F=4\bigl(\Pi_{13}-(I-\Pi_{13})\bigr)F.
\]
Then, for $F\in\mathcal C_+$, $\|S_{0,3}\|\le 2\sqrt{2}$ and for $F\in\mathcal C_-$, $\|S_{0,3}\|\le \frac73$.

\subsection{Repeated three-spin regions}
Place a noisy pair at both ends and between successive three-spin quiet intervals. 
For $q\ge1$ intervals, $N=5q+2$ and $|S|=2q+2$.
All physical exchange bonds are present. 
On macroscopic operators the noisy--noisy bonds vanish and the quiet--quiet bonds give
\begin{equation}\label{eq:tensorsums}
B=\sum_{\nu=1}^qB_\nu,\quad
M=C^\dagger C=\sum_{\nu=1}^qM_\nu,\quad
\overline M=\sum_{\nu=1}^q\overline M_\nu,\quad
S_0=\sum_{\nu=1}^qS_{0,\nu}.
\end{equation}
For $M$ the equality follows from orthogonality of outputs on distinct noisy sites; the noisy pairs ensure that two different quiet intervals never send a signal into the same noisy site. 
For the averages, operators acting on different intervals commute, so $e^{-sB}M_\nu e^{sB}=e^{-sB_\nu}M_\nu e^{sB_\nu}$.

Decompose each local operator space into its identity and traceless subspaces. 
The global macroscopic space is an orthogonal sum of sectors indexed by nonempty sets of active intervals. 
On a sector with $r$ active intervals, we have 
\begin{equation}\label{eq:activesector}
4rI\preceq\overline M\preceq16rI,\quad
0\preceq M\preceq16rI,\quad \|S_0\|\le3r.
\end{equation}
All three operators preserve these sectors. 
Choose $\alpha=0$ and put
$R=\overline M^{-1}$, $T=CR$, $S=\operatorname{sym}(RS_0)$,
$U=CRC^\dagger$. 
On each sector,
\[
\|S\|\le\tfrac34,\qquad T^\dagger T=RMR\preceq r^{-1}I.
\]
Also, $M\preceq4\overline M$, so $R^{1/2}MR^{1/2}\preceq4I$.
We have the following bounds on the entire centered space:
\begin{equation}\label{eq:globalobjects}
G=I,\qquad \|T\|\le1,\quad \|U\|\le4,
\quad \|S\|\le\tfrac34,\quad \|C\|\le4\sqrt q.
\end{equation}
It is essential to estimate $R$ and $S_0$ in the same active sector.
Bounding $\|S_0\|$ globally first would introduce an unnecessary
factor $q$.
 
If $Cu=0$, orthogonality of local channels forces $u$ to be identity on each interval's endpoints. 
If also $CBu=0$, internal motion in any other interval leaves these endpoint identities unchanged and gives zero in that interval's channel. 
The local depth-two argument therefore forces every central site to be identity as well. 

\begin{proposition}[Explicit polynomial mixing bound]\label{prop:repeated}
For the geometry above, define
\begin{equation}\label{eq:explicitrepeated}
b_N=6\sqrt q+8(N-1)+4g,\qquad
\varepsilon_N=\min\left\{\frac15,\frac{4g}{8+b_N^2}\right\}.
\end{equation}
Then
\begin{equation}\label{eq:repeatedmix}
t_{\mathrm{mix}}(\eta)\le\frac3{J\varepsilon_N}
\log\frac{\sqrt{3(2^N-1)}}{2\eta}
=O_g\!\left(J^{-1}N^2[N+\log(1/\eta)]\right).
\end{equation}
\end{proposition}
\begin{proof}
By \eqref{eq:chainmicro}, $DT=4gT$. 
Equations \eqref{eq:chainnorms} and \eqref{eq:globalobjects} therefore give
\[
\|K\|\le2\|C\|\|S\|+(\|E\|+\|B\|+4g)\|T\|\le b_N,
\qquad \|H_1\|\le2\|S\|+\|T\|\le\tfrac52.
\] 
Since $G=I$,
\[
q_{\mathrm{abs}}
\le\frac{4+b_N^2/2}{4g}.
\]
Thus, $\varepsilon_N\|H_1\|\le1/2$ and $\varepsilon_Nq_{\mathrm{abs}}\le1/2$. 
Since $\varepsilon_N\le4g$, Theorem~\ref{thm:energy} gives $\lambda=\varepsilon_N/3$ and $\kappa\le3$.
Theorem~\ref{prop:mixing} proves the explicit bound.
At fixed $g>0$, $\varepsilon_N^{-1}=O_g(N^2)$, while the logarithm is $O(N+\log(1/\eta))$. 
\end{proof}

\begin{corollary}[Repeated intervals of fixed length]\label{cor:fixedlength}
Fix an integer $\ell\ge1$ and $g=\gamma/J>0$. Place a noisy pair
at each end of the open chain and between consecutive quiet intervals,
each of length $\ell$. With $q\ge1$ intervals, $N=q(\ell+2)+2$.
There is a constant $C_{\ell,g}<\infty$, independent of $q$ and $\eta$,
such that for $0<\eta<1/2$,
\[
 t_{\mathrm{mix}}(\eta)\le
 \frac{C_{\ell,g}}{J}\,N^2\bigl[N+\log(1/\eta)\bigr].
\]
\end{corollary}
\begin{proof}
On the traceless operator space of one interval, Lemma~\ref{lem:peeling} and Proposition~\ref{prop:positive} give $a_\ell:=\lambda_{\min}(\overline M_\ell)>0$. 
Set $b_\ell=\|M_\ell\|$ and $s_\ell=\|S_{0,\ell}\|$, with $S_{0,\ell}$ defined by \eqref{eq:compen}. These constants are finite for fixed $\ell$.
Distinct intervals send their outputs to distinct noisy sites. 
Thus the sums \eqref{eq:tensorsums} hold for length $\ell$ as well.
Each local summand annihilates the identity and preserves its orthogonal complement. 
On a sector with $r\ge1$ traceless factors this gives
\[
 \overline M\succeq r a_\ell I,\qquad
 0\preceq M\preceq r b_\ell I,\qquad \|S_0\|\le r s_\ell .
\]
Set $R=\overline M^{-1}$, $T=CR$, $S=\operatorname{sym}(RS_0)$ and
$U=CRC^\dagger$. 
On this sector $\|R\|\le(ra_\ell)^{-1}$, hence $\|S\|\le s_\ell/a_\ell$ and $\|T^\dagger T\|=\|RMR\|\le b_\ell/(ra_\ell^2)$.
Also $M\preceq (b_\ell/a_\ell)\overline M$ on every sector. 
Consequently, $\|U\|=\|R^{1/2}MR^{1/2}\|\le b_\ell/a_\ell$ globally
and $\|C\|\le\sqrt{q b_\ell}$.

Here, $G_0=I$ and $DT=4gT$ by \eqref{eq:chainmicro}.
Using \eqref{eq:chainnorms} in \eqref{eq:crbl22} gives
$\|K_0\|\le2\|C\|\|S\|+[8(N-1)+4g]\|T\|=O_{\ell,g}(N)$,
and $\|H_1\|\le2\|S\|+\|T\|=O_\ell(1)$.
Since $D\succeq4gI$ on the microscopic space, the absorption
constant in Theorem~\ref{thm:energy} is at most
$(\|U\|+\|K_0\|^2/2)/(4g)=O_{\ell,g}(N^2)$.
Choose $\varepsilon=c_{\ell,g}N^{-2}$ with $c_{\ell,g}>0$ small enough
that \eqref{eq:epco2w} holds and $\varepsilon\le4g$.
Then, $\lambda=\varepsilon/3$ and $\kappa\le3$.
The claim follows from \eqref{eq:micert}. 
\end{proof}

\noindent\textit{Fixed total noise rate.}
For the three-spin intervals of Proposition~\ref{prop:repeated}, fix
$\Gamma_{\rm tot}=3k\gamma$, where $k=2q+2$ is the number of noisy
sites, and set $a=\Gamma_{\rm tot}/J>0$. Since $k\asymp N$,
$g_N=a/(3k)\asymp_a N^{-1}$. Substituting $g_N$ into the explicit
coefficients \eqref{eq:explicitrepeated} gives $b_N=O_a(N)$ and
\[
 \varepsilon_N^{-1}
   =\max\left\{5,\frac{8+b_N^2}{4g_N}\right\}=O_a(N^3).
\]
Thus \eqref{eq:repeatedmix} yields
$t_{\mathrm{mix}}(\eta)\le (C_a/J)N^3[N+\log(1/\eta)]$.

\subsection{One boundary reservoir: a quantitative all-size bound}
Let $S=\{1\}$ and $m=N-1\ge2$. Then $D=4gI$ on the microscopic space,
and on macroscopic observables
\begin{equation}\label{eq:boundaryM}
M=8\Pi_2,\qquad \|C\|=\sqrt8=:c,\qquad
\|B\|\le b:=4(m-1).
\end{equation}
Lemma~\ref{lem:peeling} gives $m_0=m$. We now give quantitative
estimates.

\begin{lemma}[Discrete boundary observability]\label{lem:boundarydiscrete}
For every centered macroscopic variable $v$,
\begin{equation}\label{eq:boundarymu}
\sum_{j=0}^{m-1}\|CB^jv\|_2^2\ge\mu_m\|v\|_2^2,
\qquad \mu_m=\frac8{m(2m)^{2(m-1)}}.
\end{equation}
\end{lemma}
\begin{proof}
Decompose the macroscopic space according to the first nonidentity site:
$\mathcal V_r$ consists of words identity on sites $1,\ldots,r$
and nonidentity on site $r+1$, for $1\le r\le m$. 
Write $Q_r$ for its orthogonal projection, $B_{rs}=Q_rBQ_s$, and $L_r=B_{r,r+1}$. 

A nearest-neighbor commutator changes that first site by at most one, so $B_{rs}=0$ for $|r-s|>1$.
The single-site Pauli identity preceding \eqref{eq:localM} applies at the interface between layers $r$ and $r+1$. 
Every word in $\mathcal V_{r+1}$ has a nonidentity entry at site $r+2$, so the interface coupling gives
\[
L_r^\dagger L_r=8I_{\mathcal V_{r+1}},\qquad
\|L_r\|=c,\qquad L_r^+=L_r^\dagger/8,
\qquad M=8Q_1.
\]
For $v_r=Q_rv$ the block equation for $Q_rBv$ yields
\[
v_{r+1}=L_r^+(Q_rBv-B_{rr}v_r-B_{r,r-1}v_{r-1}).
\]
Apply the same identity to $B^jv$. 
Inductively, there are maps $F_{rj}$ such that
\[
Q_rv=\sum_{j=0}^{r-1}F_{rj}Q_1B^jv.
\]
If $s_r=\sum_j\|F_{rj}\|$, their construction gives $s_0=0$, $s_1=1$, and
\[
s_{r+1}\le\frac{1+b}{c}s_r+s_{r-1}.
\]
Since $2m\ge(1+b)/c+1$, induction gives $s_r\le(2m)^{r-1}$.
Consequently,
\[
\|v\|_2^2=\sum_r\|Q_rv\|_2^2
\le m(2m)^{2(m-1)}\sum_{j=0}^{m-1}\|Q_1B^jv\|_2^2.
\]
Using $M=8Q_1$ proves \eqref{eq:boundarymu}.
\end{proof}

Define explicitly
\begin{align}
\tau_N&=\frac1{64(m-1)},\qquad L=5m,
\qquad R_m=\frac m8[128m(m-1)]^{2(m-1)},\nonumber\\
A_N&=8R_mL^3\,64^{L-1}((m-1)!)^2.
\label{eq:boundaryconstants}
\end{align}

\begin{lemma}[A quantitative observation window]\label{lem:boundarywindow}
For every $N\ge3$,
\begin{equation}\label{eq:boundarywindow}
W_{\tau_N}\succeq A_N^{-1}I,\qquad
A_N\le125\,2^{44m-20}m^{6m-2}.
\end{equation}
\end{lemma}
\begin{proof}
For $\|v\|_2=1$, expand
$Ce^{\tau_N tB}v=P(t)+r(t)$ on $0\le t\le1$, where
$P(t)=\sum_{j=0}^{L-1}t^j\tau_N^jCB^jv/j!$.
The $L\times L$ matrix $H_{ij}=1/(i+j+1)$,
$0\le i,j<L$, satisfies
\[
\lambda_{\min}(H)\ge\delta_L:=\frac1{2L^3\,64^{L-1}}.
\]
To see the bound, define
\[
 p_k(t)=\frac{\sqrt{2k+1}}{k!}
        \frac{d^k}{dt^k}\bigl[t^k(t-1)^k\bigr].
\]
All derivatives of order less than $k$ of the bracketed polynomial vanish at both endpoints. 
Integrating by parts $k$ times shows that $p_k$ is orthogonal to every polynomial of lower degree.
Its leading coefficient is $\sqrt{2k+1}\binom{2k}{k}$, so the same integration by parts in $\int_0^1 p_k(t)^2\,dt$ gives $(2k+1)\binom{2k}{k}\int_0^1 t^k(1-t)^k\,dt=1$, using the elementary beta integral $\frac{k!^2}{(2k+1)!}$.
Expansion of $(t-1)^k$ before differentiation gives the coefficient of $t^j$ as $\sqrt{2k+1}(-1)^{k+j}\binom{k}{j}\binom{k+j}{j}$.

Their triangular coefficient matrix $U$ obeys $UHU^T=I$, hence
$H^{-1}=U^TU$. Each coefficient has modulus at most
$\sqrt{2L}\,8^{L-1}$; summing at most $L^2$ squared coefficients
gives $\|H^{-1}\|\le2L^3\,64^{L-1}$.

Lemma~\ref{lem:boundarydiscrete} now give
\begin{equation}\label{eq:boundaryP}
\|P\|_{L^2(0,1)}^2
\ge\delta_L\sum_{j=0}^{m-1}\frac{\tau_N^{2j}}{(j!)^2}\|CB^jv\|_2^2
\ge\frac{\delta_L\mu_m\tau_N^{2m-2}}{((m-1)!)^2}=:\mathcal B.
\end{equation}
{Only the first $m$ coefficients are used in this lower bound.}
Since $\tau_N b=1/16$, the exponential series gives
\[
\|r\|_{L^2(0,1)}\le c e^{1/16}\frac{16^{-L}}{L!},\qquad
R_m=(\mu_m\tau_N^{2m-2})^{-1}.
\]
Dividing by $\sqrt{\mathcal B}$ yields
\[
\frac{\|r\|_{L^2}}{\sqrt{\mathcal B}}
\le\frac{e^{1/16}}2L^{3/2}2^{-L}
\frac{(m-1)!}{L!}\sqrt{R_m}.
\]
For $L=5m$ the following integer inequality holds:
\begin{align*}
\frac{2(5m)^3R_m((m-1)!)^2}{4^{5m}((5m)!)^2}
&\le125\,2^{4m-16}m^{-4m-2}\\
&=\frac{125}{65536m^2}\Bigl(\frac{16}{m^4}\Bigr)^m<1.
\end{align*}

Indeed, $(5m)!/(m-1)!\ge m^{4m+1}$ and $R_m\le(m/8)(128m^2)^{2(m-1)}$. 
The reverse triangle inequality gives $\|P+r\|_{L^2}^2\ge\mathcal B/4=A_N^{-1}$.
This is precisely the first assertion of \eqref{eq:boundarywindow}.
Finally, using $(m-1)!\le m^{m-1}$ in \eqref{eq:boundaryconstants} proves its stated upper bound for $A_N$.
\end{proof}

\begin{proposition}[An all-size boundary mixing bound]\label{prop:boundarymix}
For $N\ge3$ set $\tau=\tau_N$ and define the scalar bounds
\begin{align}
\Phi_N&=c/2+4\tau,\qquad
\mathcal M_N=c[8(N-1)+4g+8\tau],\nonumber\\
\mathcal R_N&=8+A_N\mathcal M_N^2/2,\qquad
\varepsilon_N^{\mathrm{bdry}}
=\min\{(4\Phi_N)^{-1},\,2g/\mathcal R_N\}.
\label{eq:boundaryepsilon}
\end{align}
Then
\begin{equation}\label{eq:boundarymix}
t_{\mathrm{mix}}(\eta)
\le\frac{3A_N}{J\varepsilon_N^{\mathrm{bdry}}}
\log\frac{\sqrt{3(2^N-1)}}{2\eta}
\le J^{-1}\exp[O_g(N\log N)]\,[N+\log(1/\eta)].
\end{equation}
\end{proposition}
\begin{proof}
We have $s_\tau\le\tau\|C\|^2/2=4\tau$, $\varphi_\tau\le\Phi_N$, $M_\tau\le\mathcal M_N$, and $\kappa_\tau=\lambda_{\min}(G_\tau)\ge\tau/A_N$.
Thus the absorption constant in \eqref{eq:rtde0} obeys $R_\tau\le\mathcal R_N$.
Our choice gives $\varepsilon\varphi_\tau\le1/4$ and $\varepsilon R_\tau\le2g<4g=\lambda_{\mathrm{mic}}$.
In Theorem~\ref{thm:quhyt}, therefore, $\xi_0\ge1/4$, $\xi_1\le3/4$, and
\[
\xi_2\ge\min\{\varepsilon/(2A_N),2g\}
=\varepsilon/(2A_N).
\]
For the last equality use $\varepsilon\le2g/\mathcal R_N$, $\mathcal R_N\ge8$, and $A_N\ge1$.
Hence $\Gamma\le\sqrt3$ and $\widetilde\lambda\ge\varepsilon/(3A_N)$ in dimensionless time. The trace-distance argument of {Theorem~\ref{prop:mixing}} proves the first bound. 
At fixed $g$, $\mathcal M_N=O_g(N)$ and $A_N=\exp[O(N\log N)]$, so $3A_N/\varepsilon=\exp[O_g(N\log N)]$.
\end{proof}

\subsection{Direct observation with internal motion}
Consider $p\ge2$ copies of the five-site pattern
\[
\circ\ \bullet\ \circ\ \bullet\ \circ,
\]
where $\bullet$ denotes a noisy site, with all bonds retained
between successive copies. 
The noisy site at position $2$ of a copy has quiet neighbors $a,b$, and the noisy site at position $4$ has quiet neighbors $b,c$. 
Orthogonality at different noisy sites shows that $Cu=0$ is equivalent, within every copy, to
\[
[\sigma_\alpha^{(a)}+\sigma_\alpha^{(b)},u]=0,
\qquad
[\sigma_\alpha^{(b)}+\sigma_\alpha^{(c)},u]=0,
\qquad \alpha=1,2,3.
\]
If $u$ commutes with both displayed families it commutes with their
commutators. 
For distinct axes $\alpha,\beta$ these commutators are $[\sigma_\alpha^{(b)},\sigma_\beta^{(b)}]
=2i\epsilon_{\alpha\beta\delta}\sigma_\delta^{(b)}$.
Thus, $u$ commutes with all Pauli matrices at $b$, and subtracting
these from the original sums gives commutation with all Pauli
matrices at $a$ and $c$ as well. 
Repeating for every copy forces $u$ to be scalar on all quiet sites. 
On $\mathcal K_0$ this means $u=0$. 
Hence, $C$ is injective and $m_0=1$. 
On the other hand, the last quiet spin of one copy and the first quiet spin of the next have a retained exchange bond, whose commutator is nonzero on macroscopic observables. 
Therefore, $B\ne0$.

\subsection{A reflection obstruction}
For an odd uniform chain $N\ge3$, put noise only at
$j_0=(N+1)/2$. Let $\mathcal V$ be the unitary which reverses
the order of the spins. Uniform exchange implies
$[H_N,\mathcal V]=0$, while reflection fixes the central site and
therefore $[\sigma_a^{(j_0)},\mathcal V]=0$ for every $a$.
Thus $A\mathcal V=D\mathcal V=0$. The centered observable
\[
F=\mathcal V-d^{-1}\operatorname{tr}(\mathcal V)I
\]
is nonzero and conserved. This violates (H2) by
{the definition of the observation depth, since $CF=BF=0$}. In particular convergence of all states
to $I/d$ is impossible: a state whose expectation of $F$ is nonzero
keeps that expectation for all time, whereas $I/d$ has expectation zero.

\section*{Declaration of generative AI use}
We used ChatGPT (OpenAI, [GPT-6.2 ASTRA]) to help derive the mixing-time bounds for the Heisenberg spin chain presented in Sec. 5 of the Supplemental Material. 
In particular, we used a proof generated by ChatGPT to establish lower bounds on the observation operator for specific arrangements of noisy sites. 
We also used ChatGPT to edit the English and identify typographical errors in the manuscript.
We take full responsibility for the correctness of the results.







\bibliography{reference}